\documentclass{CUP-JNL-DTM}

\usepackage{graphicx}
\usepackage{subcaption}
\usepackage{caption}
\usepackage{multicol,multirow}
\usepackage[figuresright]{rotating}
\usepackage{array}
\usepackage{geometry}

\usepackage{booktabs}
\usepackage{tabularx}
\usepackage{longtable}

\usepackage{ifpdf}
\usepackage[T1]{fontenc}
\usepackage[utf8]{inputenc}
\usepackage[backend=biber,style=numeric-comp,sorting=none,maxnames=3,minnames=2]{biblatex}
\usepackage{textcomp}
\usepackage{xcolor}
\definecolor{latent-purple}{RGB}{89,85,215}
\usepackage{nicematrix}
\usepackage{seqsplit}
\usepackage{tikz}
\usepackage{placeins}

\usepackage{amsthm}
\usepackage{amsmath,amssymb,amsfonts}
\usepackage{newtxtext}
\usepackage{newtxmath}

\theoremstyle{definition}

\numberwithin{equation}{section}
\usepackage{diagbox}
\usepackage{float}
\usepackage{needspace}

\usepackage[colorlinks,allcolors=latent-purple]{hyperref}
\usepackage{cleveref}
\crefname{section}{Sec.}{Secs.}
\crefname{subsection}{Sec.}{Secs.}
\crefname{subsubsection}{Sec.}{Secs.}
\crefname{figure}{Fig.}{Figs.}
\crefname{table}{Table}{Tables}
\crefname{equation}{Eq.}{Eqs.}
\crefname{algorithm}{Alg.}{Algs.}
\crefname{example}{Ex.}{Exs.}
\crefname{page}{p.}{pp.}
\crefname{line}{l.}{ll.}

\usepackage{siunitx}
\DeclareSIUnit\angstrom{\text{\AA}}
\DeclareSIUnit\molar{\textsc{M}}
\DeclareSIUnit\rpm{rpm}
\DeclareSIUnit[quantity-product = {}]{\percent}{\%}
\usepackage[acronym]{glossaries}
\makeglossaries
\glsdisablehyper

\newacronym{spr}{SPR}{surface plasmon resonance}
\newacronym{htspr}{HT-SPR}{high-throughput surface plasmon resonance}
\newacronym[
    plural={T-cell engagers},
    firstplural={T-cell engagers (TCEs)}
]{TCE}{TCE}{T-cell engager}
\newacronym{igg}{IgG}{immunoglobulin G}
\newacronym{scfv}{scFv}{single-chain variable fragment}
\newacronym{vhh}{VHH}{heavy-chain-only variable domain}
\newacronym{fab}{Fab}{antigen-binding fragment}
\newacronym{fv}{Fv}{fragment variable}
\newacronym{cdr}{CDR}{complementarity-determining region}
\newacronym{cdrh3}{CDRH3}{heavy-chain complementarity-determining region~3}
\newacronym{pdb}{PDB}{Protein Data Bank}
\newacronym{sabdab}{SAbDab}{The Structural Antibody Database}
\newacronym{bli}{BLI}{bio-layer interferometry}
\newacronym{pbmc}{PBMC}{peripheral blood mononuclear cells}
\newacronym{phd2}{PHD2}{prolyl hydroxylase domain-containing protein 2}

\usepackage{fancyhdr}
\fancyheadoffset{0pt}
\newcommand{\papertitle}[1][ ]{\raggedright \themodel{}: Antibody Design
for#1Frontier Therapeutic Challenges}

\makeatletter
\newcommand{\mainpaperlayout}{\setlength{\parskip}{0.65em}\raggedbottom
    \renewcommand{\topfraction}{0.95}\renewcommand{\bottomfraction}{0.85}\renewcommand{\textfraction}{0.06}\renewcommand{\floatpagefraction}{0.75}\setlength{\floatsep}{10pt
    plus 2pt minus 2pt}\setlength{\textfloatsep}{12pt plus 2pt minus
2pt}\setlength{\intextsep}{12pt plus 2pt minus 2pt}\setlength{\@fptop}{0pt}}
\makeatother

\usepackage[version=4]{mhchem}

\newcommand{\themodel}{{Latent-X3}}
\newcommand{\lx}{{Latent-X1}}
\newcommand{\lxtwo}{{Latent-X2}}

\newcommand{\theagent}{{Latent-Y}}
\newcommand{\llplatform}{{Latent Labs Platform}}

\newcommand{\hla}[1]{HLA-#1}

\newcommand{\invivo}{\textit{in vivo}}
\newcommand{\invitro}{\textit{in vitro}}
\newcommand{\exvivo}{\textit{ex vivo}}
\newcommand{\denovo}{\textup{de novo}}
\newcommand{\Denovo}{\textup{De novo}}

\newcommand{\ca}{\ce{C_{\alpha}}}
\newcommand{\kd}{\ensuremath{\mathrm{K}_{\mathrm{D}}}}
\newcommand{\kon}{\ensuremath{\mathrm{k}_{\mathrm{on}}}}
\newcommand{\koff}{\ensuremath{\mathrm{k}_{\mathrm{off}}}}
\newcommand{\rmax}{\ensuremath{\mathrm{R}_{\mathrm{max}}}}

\newcommand{\subfigref}[2]{Fig.~\hyperref[#1]{\ref*{#1}#2}}

\newcommand{\customcaption}[1]{\refstepcounter{figure}\caption*{\textbf{Fig.~\thefigure{}~|}~#1}}

\newcommand{\ArtType}{}
\makeatletter
\newcommand{\@opjournalheader}{}
\makeatother
\newcommand{\headeright}{}

\usepackage{tcolorbox}

\newcommand{\fullpagecaption}[4]{%
    \refstepcounter{figure}\label{#1}%
    \end{figure}%
    \begin{figure}[#2]%
    \caption*{\textbf{Fig.~\ref{#1}~|~#3}#4}}

\ifdefined\Frontmatter\else
    \newenvironment{Frontmatter}{}{}
    \providecommand{\orgaddress}[1]{#1}
    \providecommand{\city}[1]{#1}
    \renewcommand{\ca}{\ensuremath{\mathrm{C}_{\alpha}}}
    
    \renewcommand{\customcaption}[1]{\caption{#1}}
    \renewcommand{\fullpagecaption}[4]{\caption{\textbf{#3}#4}\label{#1}}
    \renewcommand{\subfigref}[2]{Fig.~\ref{#1}#2}
\fi

\begin{document}

\setcounter{figure}{0}
\setcounter{table}{0}

\begin{Frontmatter}
    \ifdefined\abstracthead
    \setlength{\parskip}{0pt}
    \makeatletter
    \pretocmd{\@maketitle}{\enlargethispage{60pt}}{}{\PackageError{frontmatter}{Page
    height patch failed}{Check the class title layout.}}
    \patchcmd{\@maketitle}{\vskip7pt}{\vskip-10pt}{}{\PackageError{frontmatter}{Title
    spacing patch failed}{Check the class title layout.}}
    \patchcmd{\@maketitle}{\vskip15.5pt}{\vskip0pt}{}{\PackageError{frontmatter}{Title
    spacing patch failed}{Check the class title layout.}}
    \patchcmd{\@maketitle}{\vskip10pt}{\vskip4pt}{}{\PackageError{frontmatter}{Author
    spacing patch failed}{Check the class title layout.}}
    \patchcmd{\@maketitle}{\vskip-7pt}{\vskip0pt}{}{\PackageError{frontmatter}{Address
    spacing patch failed}{Check the class title layout.}}
    \patchcmd{\abstracthead}{0.0001pt}{6pt}{}{\PackageError{frontmatter}{Abstract
    spacing patch failed}{Check the class abstract heading.}}
    \makeatother
    \fi
    \title[Article Title]{\papertitle[\\]
    }

    \author[]{Latent Labs Team}
    \address[]{\orgaddress{\city{London, UK \& San Francisco, USA;}
        December 10, 2026}
        \par\vspace{14pt}
        \noindent\makebox[\textwidth][c]{\includegraphics[width=0.88\textwidth]{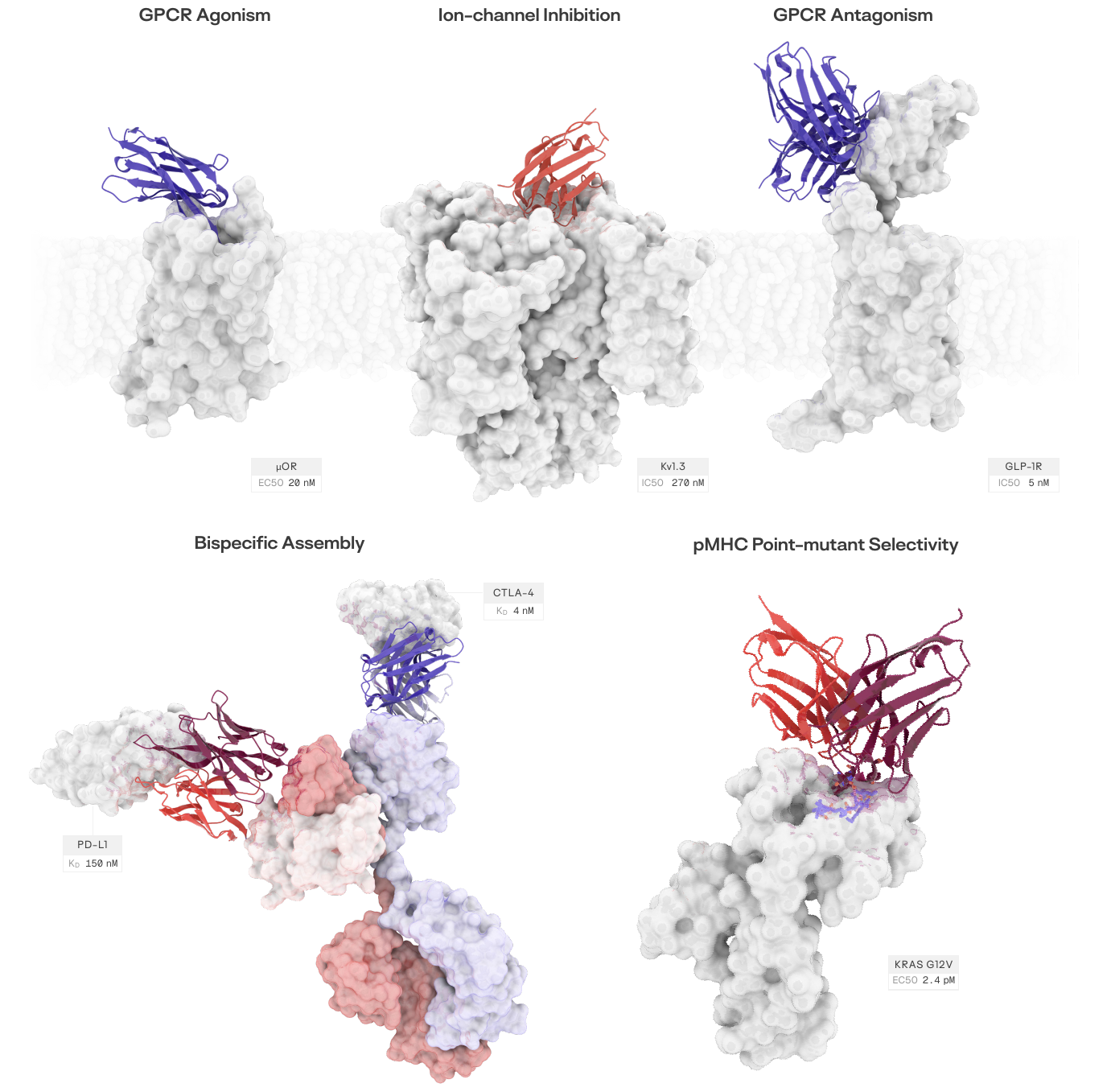}}
        \par\vspace{2pt}
        {\centering\sffamily\bfseries\fontsize{7}{9}\selectfont
            \themodel{} designs zero-shot functional antibodies
            against frontier targets and across advanced therapeutic formats.
        \par}
        \vspace{-12pt}
    }

    \abstract{
        Therapeutic antibody programmes increasingly demand more than
        high-affinity binding: antibodies that modulate difficult targets,
        distinguish closely related ones, and retain function in advanced
        formats such as bispecifics. Designing such antibodies computationally,
        from sequence alone, is a long-standing goal. With \themodel{}, we
        present a frontier AI model that represents a significant step towards
        the zero-shot design of therapeutic starting points. Antibodies designed
        by \themodel{} act as GPCR agonists and antagonists and as ion-channel
        inhibitors. Designed antibodies to a KRAS G12V peptide--MHC
        complex enable
        T-cell-mediated killing of cells displaying the cancer-associated
        peptide at picomolar concentrations while sparing those displaying the
        wild-type peptide, which differs by only a single amino acid.
        Forty bispecific constructs
        assembled from independently designed binding regions engage
        both targets
        simultaneously across three bispecific architectures and without further
        optimization. These advances reflect \themodel{}'s design precision and
        reliability, demonstrated further by selective binding across seven
        targets, three experimental structures matching the designed antibody
        complexes to atomic accuracy and a \SI{100}{\percent}
        target-level hit rate on 24
        benchmark antigens. By advancing on frontier therapeutic
        challenges in one
        model, \themodel{} constitutes the
        next step towards the computational design of human-ready molecules.
        The model is available at
        \href{https://platform.latentlabs.com}{\texttt{\fontsize{8}{11}\selectfont
        https://platform.latentlabs.com}}.
    }
\end{Frontmatter}
\clearpage

\begingroup
\mainpaperlayout
\FloatBarrier
\section[Introduction]{Introduction}
\label{sec:introduction}

Developing antibodies into medicines requires more than target binding:
antibody designs must produce the intended biological effect, be stable and
manufacturable, and minimize off-target toxicity and unwanted immune
responses~\autocite{carter2022designing,jain2017biophysical}.
Building on advances in \denovo{} binder and antibody
design~\autocite{watson2023novo,zambaldi2024novo,pacesa2025oneshot,bennett2026atomically},
computational design offers a route to addressing these requirements from the
discovery stage, and is particularly attractive for targets that are difficult
or costly to screen with conventional immunization and display methods. \lx{}
demonstrated zero-shot design of mini-binders and macrocycles~\autocite{lx1},
and \lxtwo{} enabled the zero-shot design of antibodies with high affinity,
favourable developability and low \exvivo{} immunogenicity
signals~\autocite{lx2}. These advances provide a foundation for addressing key
challenges at the frontier of zero-shot antibody design for
therapeutic discovery.

First, designed antibodies must modulate integral membrane targets, whose roles
in cell signalling and transport make them central to many disease pathways.
Binding these proteins is challenging because many expose only small
extracellular surfaces and adopt different functional
conformations~\autocite{stephens2024discovery,hutchings2017opportunities}.
Functional modulation is harder still, as agonism at G-protein-coupled receptors
(GPCRs) requires stabilizing receptor conformations that activate intracellular
signalling~\autocite{hutchings2017opportunities,ma2020structure}, whereas
ion-channel inhibition requires blocking the pore or altering channel
gating~\autocite{wulff2019antibodies}.

Second, antibodies must display high specificity to distinguish intended targets
from closely related off-target proteins. Cancer immunotherapy, for
instance, must direct immune
attack towards tumours while limiting damage to healthy tissue. Cells display
fragments of intracellular proteins on major histocompatibility complex (MHC)
class I molecules as part of normal immune
surveillance~\autocite{schumacher2015neoantigens}. Recurrent cancer
mutations can give rise to public
neoantigens shared by patients with the same HLA
allele~\autocite{pearlman2021targeting}.
Targeting these neoantigens selectively requires distinguishing peptide--MHC
(pMHC) complexes that may
differ from their wild-type counterparts by only a single amino acid
mutation~\autocite{douglass2021bispecific,hsiue2021targeting}.

Third, general-purpose antibody design must support diverse
therapeutic formats. Bispecific
antibodies, for example, have become a major focus of drug development because
they can link immune cells to tumour cells to promote killing, or improve tumour
selectivity by recognizing two markers on the same
cell~\autocite{labrijn2019bispecific,klein2024present}. However,
combining binding regions can weaken binding, obstruct target access or
destabilize the molecule, making reformatting a persistent engineering
challenge~\autocite{brinkmann2026making}. Designs with reliable transfer across
formats reduce the need for repeated cycles of engineering and experimental
optimization.

Here we introduce \themodel{}, a frontier AI model that addresses key
therapeutic challenges through zero-shot antibody design. Across biochemical,
structural and cellular studies, \themodel{} demonstrates advances in affinity,
specificity and success rate that make new therapeutic targets and antibody
formats accessible to zero-shot design. Specifically, we demonstrate:

\begin{itemize}
    \item GPCR agonists, antagonists and ion-channel inhibitors
        generated through
        zero-shot antibody design.
    \item Single-residue discrimination of a KRAS neoantigen, enabling
        selective T-cell-mediated killing of peptide-loaded cells at picomolar
        concentrations.
    \item Bispecific constructs with simultaneous dual-target
        engagement composed
        entirely of designed binding regions across three bispecific
        architectures, without further optimization.
    \item Selective recognition of intended targets over closely related human
        proteins across seven specificity campaigns.
    \item Atomic accuracy of designed binding modes, confirmed by X-ray
        crystallography and cryo-EM for three \gls{vhh} and \gls{fab} complexes.
    \item \SI{100}{\percent} target-level hit rate for zero-shot
        \gls{vhh} and \gls{igg}
        binders on a benchmark of 24 therapeutic antigens with a
        median top affinity per
        target of \SI{5.21}{\nano\molar}.
\end{itemize}

{\small
    Apply for access to \themodel{} at
    \href{https://platform.latentlabs.com}{\texttt{\fontsize{8}{11}\selectfont
    https://platform.latentlabs.com}}.
\par}

\FloatBarrier
\Needspace{11\baselineskip}
\section[Results]{Results}
\label{sec:results}

\Needspace{7\baselineskip}
\subsection{Zero-shot antibody design yields GPCR agonists, antagonists and
ion-channel inhibitors}
\label{sec:results_native_membrane}

Membrane proteins control cell signalling and transport, making them important
therapeutic targets, but their restricted extracellular surfaces and dependence
on the membrane environment make antibody discovery
challenging~\autocite{stephens2024discovery,lorente2025gpcr}. We used
\themodel{} for zero-shot antibody design against the Class~A GPCRs
\textmu-opioid receptor (\textmu OR), CCR5 and CXCR4, the Class~B GPCR GLP-1R,
the voltage-gated potassium channel Kv1.3 and the sodium--glucose cotransporter
SGLT1. For each GPCR, agonism or antagonism was specified as the intended
function at the design stage; Kv1.3 designs were intended to occlude the
extracellular pore.

Between 92 and 223 designs were screened per target, using a high-throughput
cell-surface binding screen for five targets
(\cref{fig:supp_membrane_representative_flow}) and \gls{spr} against the
purified extracellular domain for GLP-1R. Primary screening
identified binders for all
six targets: 80 of 183 designs for CXCR4, 6 of 223 for \textmu OR, 4 of 92 for
CCR5, 38 of 94 for GLP-1R, 7 of 92 for Kv1.3 and 17 of 188 for SGLT1. A subset
of the strongest primary hits was re-tested in triplicate, confirming binders
for all five targets assessed: 6 of 7 for CXCR4, 3 of 6 for \textmu OR, 3 of 4
for CCR5, 3 of 7 for Kv1.3 and 2 of 17 for SGLT1
(\cref{fig:native_membrane}d). On-cell binding across target and
off-target transfections is shown for two representative designs in
\cref{fig:supp_ht_binding_specificity}.

\begin{figure}[p]
    \centering
    \includegraphics[width=\linewidth,height=0.95\textheight,keepaspectratio]{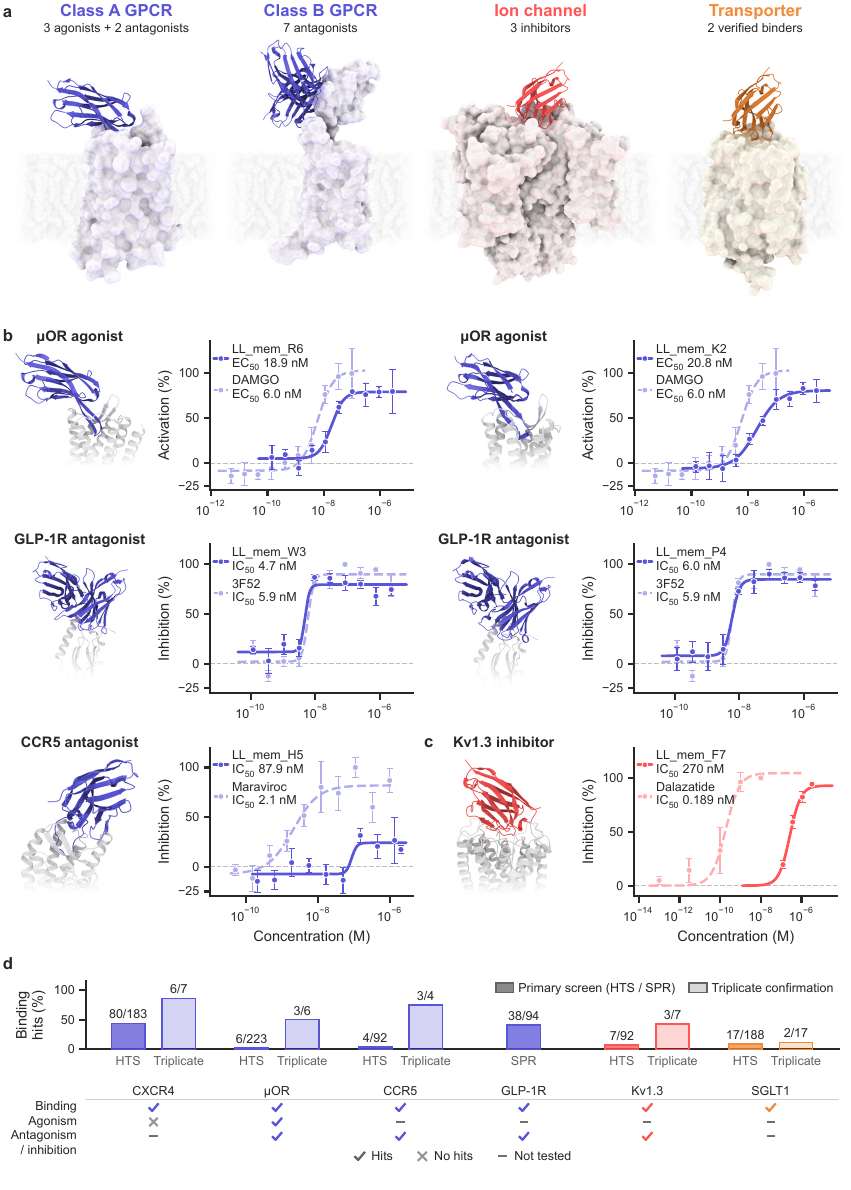}
    \fullpagecaption{fig:native_membrane}{!tbp}{Designed antibodies bind
        native membrane targets and modulate GPCR and ion-channel function.}{
        \textbf{a},~Designed complexes for four target classes, with three
        agonists and two antagonists for Class~A GPCRs, seven antagonists for
        the Class~B GPCR, three ion-channel inhibitors and two verified
        transporter binders.
        \textbf{b},~Concentration--response curves for designed GPCR modulators,
        each shown beside its designed antibody--receptor complex. Solid
        lines, designs; dashed lines, reference controls. Top, \textmu OR
        agonism by \texttt{LL\_mem\_R6}
        (\(\mathrm{EC}_{50}\) \SI{18.9}{\nano\molar}) and \texttt{LL\_mem\_K2}
        (\SI{20.8}{\nano\molar}), compared with DAMGO
        (\SI{6.0}{\nano\molar})~\autocite{handa1981analogues}.
        Middle, GLP-1R antagonism by \texttt{LL\_mem\_W3}
        (\(\mathrm{IC}_{50}\) \SI{4.7}{\nano\molar}) and \texttt{LL\_mem\_P4}
        (\SI{6.0}{\nano\molar}), compared with 3F52
        (\SI{5.9}{\nano\molar})~\autocite{hennen2016structural}.
        Bottom left, CCR5 antagonism by \texttt{LL\_mem\_H5}
        (\(\mathrm{IC}_{50}\) \SI{87.9}{\nano\molar}), compared with
        maraviroc (\SI{2.1}{\nano\molar})~\autocite{dorr2005maraviroc}.
        Points show mean \(\pm\) SD across four wells per concentration,
        normalized to plate vehicle and maximum mean reference-control
        response. Lines show four-parameter logistic fits.
        \textbf{c},~Kv1.3 inhibition by \texttt{LL\_mem\_F7}
        (\(\mathrm{IC}_{50}\) \SI{270}{\nano\molar}), compared with
        dalazatide (\SI{0.189}{\nano\molar})~\autocite{tarcha2017safety},
        measured by automated whole-cell patch-clamp. Points show mean
        \(\pm\) SD across 2--4 cells per concentration for
        \texttt{LL\_mem\_F7} and
        4--6 for dalazatide. Curve extensions beyond measured concentrations
        in \textbf{b,c} are model extrapolations.
        \textbf{d},~Binding hit rates from primary screening and triplicate
        confirmation of selected primary hits, with hits/tested shown above
        each bar. Primary screening used cell-surface assays, except for
        GLP-1R, which used \gls{spr} against its purified extracellular domain.
        Below, the activity matrix indicates assays yielding hits, yielding
    no hits or not tested.}
\end{figure}

We screened GPCR activity at a single concentration in cell-based cAMP assays
and advanced the strongest designs to concentration--response measurements.
Three \textmu OR agonists were obtained. Two are shown in
\cref{fig:native_membrane}b: \texttt{LL\_mem\_R6} and \texttt{LL\_mem\_K2}, with
\(\mathrm{EC}_{50}\) values of \SI{18.9}{\nano\molar} and
\SI{20.8}{\nano\molar}, compared with \SI{6.0}{\nano\molar} for the peptide
agonist DAMGO~\autocite{handa1981analogues}. Both activated the receptor to
approximately \SI{80}{\percent} of the maximum response produced by
DAMGO, at potencies
within fourfold of the peptide agonist. Agonism was also screened against
CXCR4 and returned no hits (\cref{fig:native_membrane}d).
Single-dose \textmu OR agonist and GLP-1R antagonist screens are shown in
Supplementary
\cref{fig:supp_oprm1_agonist_screen,fig:supp_glp1r_antagonist_screen},
respectively.

Antagonism was tested against GLP-1R, CCR5 and \textmu OR, yielding seven
Class~B and two Class~A antagonists (\cref{fig:native_membrane}a). The seven
GLP-1R antagonists had \(\mathrm{IC}_{50}\) values from
\SI{4.7}{\nano\molar} to \SI{50.1}{\nano\molar}; \texttt{LL\_mem\_W3} and
\texttt{LL\_mem\_P4} gave \SI{4.7}{\nano\molar} and \SI{6.0}{\nano\molar},
compared with \SI{5.9}{\nano\molar} for the reference antagonist antibody
3F52~\autocite{hennen2016structural} (\cref{fig:native_membrane}b). For CCR5,
\texttt{LL\_mem\_H5} partially inhibited signalling, with a fitted
\(\mathrm{IC}_{50}\) of \SI{87.9}{\nano\molar} compared with
\SI{2.1}{\nano\molar} for the small-molecule antagonist maraviroc, reaching
approximately \SI{30}{\percent} of the maximum inhibition produced by
maraviroc~\autocite{dorr2005maraviroc}. For \textmu OR, one design reduced the
DAMGO response in a concentration-dependent manner, reaching
\SI[uncertainty-mode=separate,separate-uncertainty-units=bracket]{98
\pm 23}{\percent} reversal (mean \(\pm\) SD) at \SI{2.8}{\micro\molar}, although
an \(\mathrm{IC}_{50}\) could not be reliably determined.

Kv1.3 inhibition was measured by automated whole-cell patch-clamp.
Concentration--response measurements confirmed three inhibitors with
\(\mathrm{IC}_{50}\) values from \SI{270}{\nano\molar} to
\SI{380}{\nano\molar}. The most potent, \texttt{LL\_mem\_F7}, gave an
\(\mathrm{IC}_{50}\) of \SI{270}{\nano\molar}, compared with
\SI{0.189}{\nano\molar} for the reference peptide inhibitor
dalazatide~\autocite{tarcha2017safety} (\cref{fig:native_membrane}c).
Current traces for \texttt{LL\_mem\_F7} are shown in
Supplementary \cref{fig:supp_prot223603_traces}. These results demonstrate
inhibition of ion conduction by zero-shot designed antibodies.

The 15 functional hits differed from their nearest matches in the
\glsdisp{sabdab}{Structural Antibody Database (SAbDab)} by 15--27 amino-acid
edits across concatenated \gls{cdr} sequences (median, 19) and 5--13 edits when
comparing \glsdisp{cdrh3}{CDRH3} alone (median, 9), measured by Levenshtein
distance~\autocite{dunbar2014sabdab}.

Together, these results demonstrate zero-shot design of antibodies that bind
multi-spanning membrane proteins in their native environment and modulate
GPCR and ion-channel function, with three agonists and two antagonists against
Class~A GPCRs, seven antagonists against a Class~B GPCR, and three inhibitors
of an ion channel. Potencies of the best designs are comparable to the
reference antagonist at GLP-1R and approach the reference agonist at
\textmu OR. Designed antibodies therefore deliver receptor and channel
modulation directly from computation, without experimental optimization.
These results build on prior work demonstrating functional \denovo{}
miniprotein modulators of GPCRs~\autocite{muratspahic2026novo}.
The GLP-1R antagonists and Kv1.3 inhibitors extend demonstrated functional
\denovo{} antibody design for membrane proteins beyond Class~A
GPCRs~\autocite{nabla2025gpcr,chai2025drug,aglietti2026design}.

\Needspace{7\baselineskip}
\subsection{Designed pMHC binders enable mutant-selective T-cell killing}
\label{sec:results_pmhc}

Class I MHC molecules display
fragments of intracellular proteins on the cell
surface~\autocite{neefjes2011systems}, making intracellular antigens
accessible to targeting by T cells and antibody-based
therapeutics~\autocite{douglass2021bispecific,nathan2021overall}.
Viral antigens, tumour-associated antigens (TAAs) and mutant
cancer-associated neoantigens provide interesting targets for
therapeutic interventions. However, the central challenge in
targeting pMHC targets is selectivity such that the
therapeutic only detects the target and leaves a vast number of
possible pMHC combinations derived from healthy endogenous proteins
untouched. In some cases, a cancer neoantigen might be only a single
amino acid mutation away from its WT counterpart, both presented by
the same HLA allele. We targeted a peptide derived from KRAS G12V, a
recurrent cancer-driving mutation~\autocite{prior2020frequency},
presented by
\hla{A*11:01}~\autocite{wang2016identification,xu2025identification,motmaen2025targeting}.
The mutant peptide VVGAVGVGK differs from the wild-type VVGAGGVGK by
a glycine-to-valine substitution that adds a small hydrophobic side
chain with no charge or hydrogen-bonding capacity, see
\subfigref{fig:pmhc}{a,b}.

Using \themodel{}, we generated 36 \gls{fab} designs in a zero-shot
setting and tested them directly as T-cell engagers
(\glsentryshortpl{TCE}), each pairing a designed pMHC-binding region
with anti-CD3
domains~\autocite{douglass2021bispecific,hsiue2021targeting}, see
\subfigref{fig:pmhc}{c}. A cell-based surface display assay
identified three binders by screening against conjugated pMHC
multimeric targets. \texttt{LL\_pmhc\_G7} and \texttt{LL\_pmhc\_E9}
bound G12V with no
detectable wild-type binding signal; \texttt{LL\_pmhc\_U4} bound G12V
preferentially and retained a residual wild-type signal. Dextramer
titrations of \texttt{LL\_pmhc\_U4} and \texttt{LL\_pmhc\_E9} demonstrated
dose-dependent binding, see \subfigref{fig:pmhc}{d}. None of the
three bound related or unrelated peptides presented by \hla{A*11:01},
or KRAS peptides presented by \hla{A*03:01}, see
\cref{fig:supp_pmhc_off_target}. We also did not observe residual
binding from \texttt{LL\_pmhc\_L6}, the parental framework formulated as a
\gls{TCE}, see \cref{fig:supp_pmhc_off_target}. A double titration varied
both antibody loading and dextramer concentration
(\cref{fig:supp_pmhc_binding_titration}).

\begin{figure}[p]
    \centering
    \includegraphics[width=\linewidth,height=0.93\textheight,keepaspectratio]{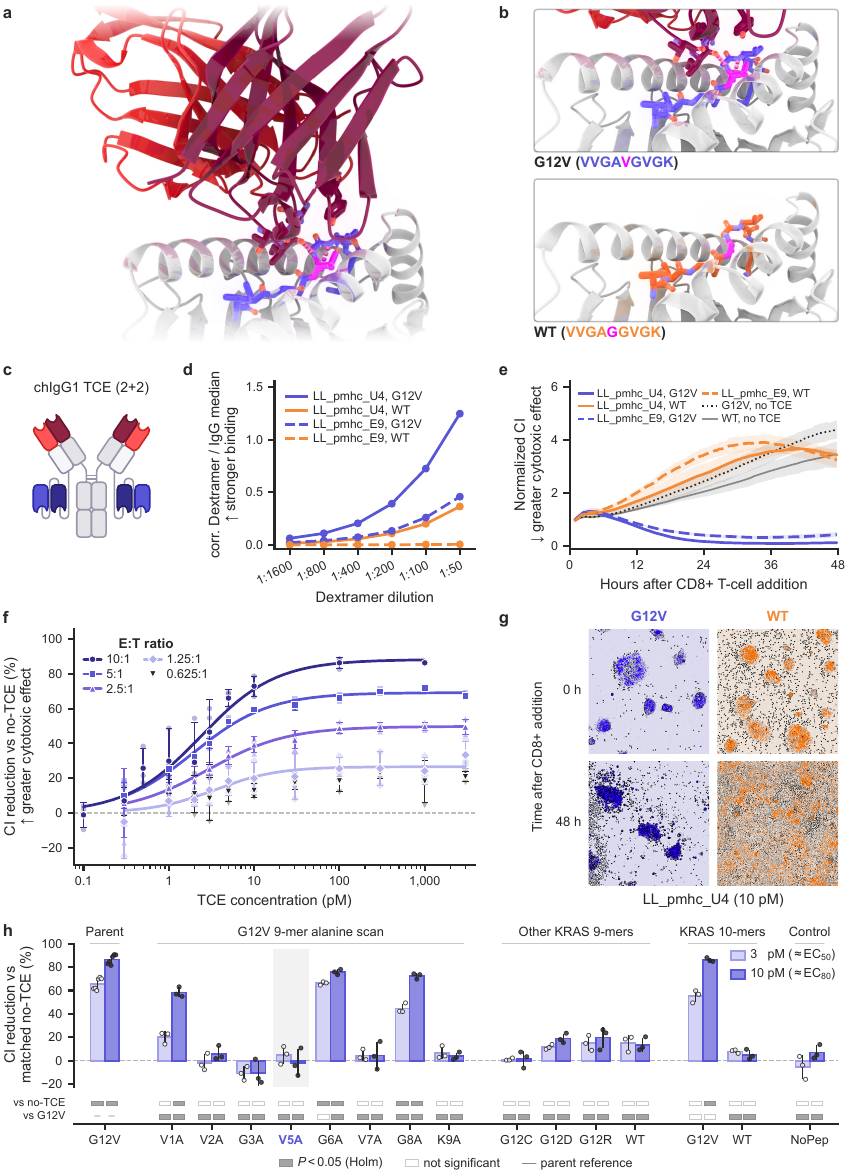}
    \fullpagecaption{fig:pmhc}{!tbp}{\Denovo{} \glspl{fab}
            achieve single-residue discrimination of a KRAS neoepitope in
        a T-cell engager format.}{
        \textbf{a},~Design model of the \texttt{LL\_pmhc\_U4} \gls{fab} bound
        to KRAS G12V presented by \hla{A*11:01}.
        \textbf{b},~Close-up of the bound peptide for G12V (top) and
        wild-type (bottom), with the substituted residue highlighted.
        \textbf{c},~chIgG1 \gls{TCE} (2+2) schematic.
        \textbf{d},~G12V and wild-type dextramer titrations of
        \texttt{LL\_pmhc\_U4} and \texttt{LL\_pmhc\_E9} (\(n=1\));
        y-axis, corrected
        dextramer MFI normalized by \gls{igg} MFI.
        \textbf{e},~Real-time cytotoxicity, showing mean normalized
        cell index over \SI{48}{\hour} after addition of donor 3
        CD8\textsuperscript{+} T cells at 10:1 E:T. Wells received
        \SI{13.7}{\pico\molar} \texttt{LL\_pmhc\_U4}, \SI{1.11}{\nano\molar}
        \texttt{LL\_pmhc\_E9}, or no \gls{TCE}; shading, \(\pm 1\) SD across
        three technical wells.
        \textbf{f},~Dose-response of \texttt{LL\_pmhc\_U4} at five E:T ratios.
        Small markers, individual wells; large markers, mean \(\pm
        1\) SD (\(n=3\)); lines, three-parameter logistic fits.
        \textbf{g},~Representative microscopy of the same field at
        the nominal 0 and \SI{48}{\hour} endpoints, with
        presenter-cell nuclei pseudocoloured purple (G12V) and orange
        (wild-type), at \SI{10}{\pico\molar} \texttt{LL\_pmhc\_U4} and 10:1 E:T.
        \textbf{h},~Sensitivity of \texttt{LL\_pmhc\_U4} to the target peptide,
        given as cell-index reduction relative to peptide-matched
        no-engager controls at 10:1 E:T. The \SI{3}{\pico\molar} and
        \SI{10}{\pico\molar} doses approximate the \(\mathrm{EC}_{50}\)
        and \(\mathrm{EC}_{80}\). Points, technical wells; bars, mean
        \(\pm 1\) SD (\(n=6\) for the G12V 9-mer, \(n=3\) elsewhere). The
        two rows beneath the bars give significance against
        peptide-matched no-engager controls (top) and against the
    same-dose G12V 9-mer (bottom).}
\end{figure}

We evaluated \texttt{LL\_pmhc\_U4} and \texttt{LL\_pmhc\_E9} in
co-cultures of primary
human CD8\textsuperscript{+} T cells with HEK293T cells expressing
\hla{A*11:01} and loaded with the mutant or the wild-type peptide,
monitoring presenter-cell adherence by electrical impedance. At an
effector-to-target (E:T) ratio of 10:1, the mean normalized cell
index \SI{24}{\hour} after T-cell addition was \SI{93}{\percent} and
\SI{83}{\percent} lower in mutant-peptide wells with
\SI{13.7}{\pico\molar} \texttt{LL\_pmhc\_U4} and \SI{1.11}{\nano\molar}
\texttt{LL\_pmhc\_E9} respectively than in matched no-engager controls, while
wild-type wells followed the no-engager controls, see
\subfigref{fig:pmhc}{e}. \(\mathrm{EC}_{50}\) values were
\SI{2.38}{\pico\molar} and \SI{183}{\pico\molar}. Killing was
dose-dependent down to a 1.25:1 E:T ratio, and imaging at
\SI{48}{\hour} confirmed clearance of G12V presenters at
\SI{10}{\pico\molar} \texttt{LL\_pmhc\_U4} alongside continued growth of
wild-type presenters, see \subfigref{fig:pmhc}{f,g}. In a separate
co-culture assay with \texttt{LL\_pmhc\_U4}, we measured CD8\textsuperscript{+}
T-cell activation by CD69 and CD137 co-expression
(\cref{fig:supp_pmhc_cd8_activation}). Representative gates for the binding
and activation assays are shown in \cref{fig:supp_pmhc_representative_flow}.

To probe the target selectivity of \texttt{LL\_pmhc\_U4} further, we measured
cytotoxic activity of \texttt{LL\_pmhc\_U4} against single alanine
substitutions of the G12V 9-mer and against related KRAS peptides, at
concentrations approximating its \(\mathrm{EC}_{50}\) and
\(\mathrm{EC}_{80}\), see \subfigref{fig:pmhc}{h}. While the former
dose provides sensitivity to modest shifts in cytotoxicity near the
steepest part of the dose-response curve, the latter highlights
substitutions that markedly impair killing even at an effective dose.
The parent G12V peptide gave cell-index reductions of
\SI{66}{\percent} at \SI{3}{\pico\molar} and \SI{87}{\percent} at
\SI{10}{\pico\molar}. Substituting the valine introduced by the G12V
mutation removed activity, as did substitutions at V2, G3, V7 and K9;
only G6A and G8A retained significant killing at both doses, with V1A
active at the higher dose alone. The variants G12C, G12D and G12R,
the wild-type peptide and a no-peptide control gave no activity
distinguishable from no \gls{TCE} controls. In addition, T cells reacted
against the G12V 10-mer (VVVGAVGVGK) at a comparable level to the
9-mer while sparing the wild-type 10-mer (VVVGAGGVGK).

Peptide loading can influence cytotoxicity through endogenous T-cell
receptor recognition, and CD3 engagement can contribute activity
independent of the intended pMHC target. To distinguish these
effects, we compared each \gls{TCE} with three controls under the
same peptide-loading conditions: no \gls{TCE}, an isotype \gls{TCE}
and \texttt{LL\_pmhc\_L6}. At \SI{36}{\hour}, \texttt{LL\_pmhc\_U4} showed no
significant reduction in normalized cell index with the wild-type
9-mer. \texttt{LL\_pmhc\_E9} produced a significant reduction with the
wild-type 9-mer relative to all three controls. Its reduction
relative to no \gls{TCE} (\SI{27}{\percent}) was statistically
indistinguishable from its response to an unrelated influenza peptide
(\SI{21}{\percent}; \cref{fig:supp_pmhc_matched_controls}). Further, we
observed modest activity with \texttt{LL\_pmhc\_E9} in WT-loaded wells,
although the data do not establish that this activity was specific to
wild-type KRAS. Both engagers showed their largest mean reductions in
cell index at the two highest G12V peptide loadings, \SI{1}{\micro\molar}
and \SI{10}{\micro\molar} (\cref{fig:supp_pmhc_g12v_titration}).

Besides \denovo{} miniprotein binders to
pMHC~\autocite{householder2025novo,johansen2025novo,liu2025design},
prior \denovo{} pMHC antibody studies have reported selective
binding~\autocite{bennett2026atomically,chai2025drug} or
T-cell-mediated killing following yeast-display enrichment of large
libraries~\autocite{nabla2026pmhc}. Here, direct testing of 36
zero-shot \gls{fab} designs yielded soluble \glspl{TCE} that
selectively eliminate cells in the mutant condition at low-picomolar
concentrations.

\glsreset{scfv}

\Needspace{7\baselineskip}
\subsection{Bispecific antibody formats from zero-shot designed
binding domains exhibit joint target engagement}
\label{sec:results_bispecific}

Bispecific antibodies engage two targets simultaneously. Combining binding
regions can alter target accessibility or destabilize the molecule, making
retention of parental binding properties an engineering
challenge~\autocite{brinkmann2026making}. We used \themodel{} to
independently design binding regions against TIGIT, CTLA-4, PD-L1 and CD27
in a zero-shot setting, then assembled them into three bispecific formats:
knobs-into-holes (KiH) antibodies with CH1/CL domain
swap~\autocite{ridgway1996knobs,schaefer2011immunoglobulin}, arm-swap
bispecific \glspl{igg} (ASBs) assembled by exchanging half-antibodies
between separately expressed parental
\glspl{igg}~\autocite{labrijn2013efficient},
and \gls{igg}--\gls{scfv} fusions~\autocite{coloma1997design}, see
\subfigref{fig:bispecific}{a}. KiH antibodies and ASBs provide one
binding site per target, whereas
\gls{igg}--\gls{scfv} fusions provide two.

\begin{figure}[!tbp]
    \centering
    \includegraphics{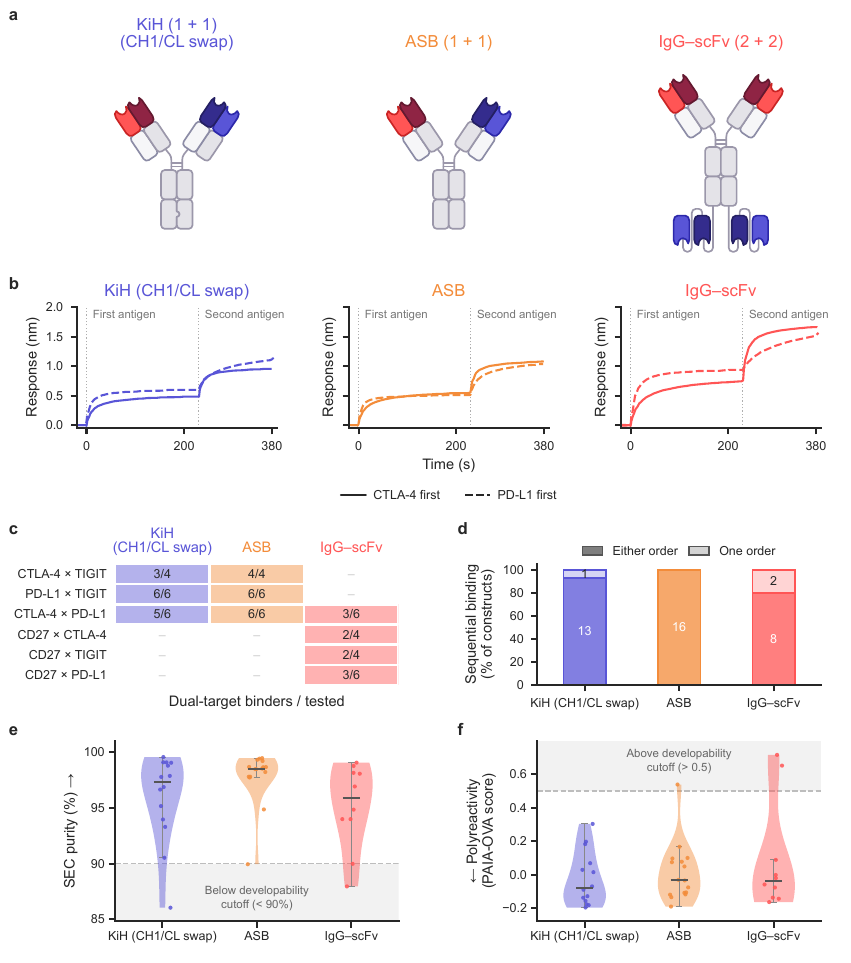}
    \customcaption{\textbf{Bispecific antibodies assembled from
            independently designed binding
        regions retain dual-target binding.}
        \textbf{a},~Schematics of the three bispecific architectures, with
        binding-site valency per target given in parentheses.
        ASB, arm-swap bispecific \gls{igg}.
        \textbf{b},~Representative sequential-binding \gls{bli} sensorgrams for
        CTLA-4~\(\times\)~PD-L1 constructs; solid lines, CTLA-4 added
        first; dashed
        lines, PD-L1 first. The dotted divider marks the transition
        from the first
        to the second antigen; sensorgrams for all 40 dual-target binders are
        shown in \cref{fig:supp_bsab_sequential}.
        \textbf{c},~Dual-target binding success by target pair and
        format, defined
        as obtaining affinity fits for both intended targets. Dashes mark
        combinations that were not assembled.
        \textbf{d},~Proportion of the 40 dual-target-binding
        bispecific constructs
        with a positive second-antigen response in both or only one
        antigen-addition
        order, grouped by format. Classification criteria are described in
        \cref{sec:supp_bispecific_assays}.
        \textbf{e,f},~Monomer content measured as SEC purity and
        polyreactivity measured by PAIA-OVA score for the same 40
        bispecific constructs;
        grey regions
        mark values beyond the developability cutoffs of \SI{90}{\percent} and
        0.5,
        respectively. Points show individual constructs; bars mark medians and
    whiskers span the range excluding outliers.}
    \label{fig:bispecific}
\end{figure}

Across the three formats and six target pairs, we assembled 52 constructs
entirely from independently designed binding regions. Of these, 40 yielded
affinity fits for both intended targets: 14 of 16 KiH antibodies, all 16
ASBs and 10 of 20 \gls{igg}--\gls{scfv}
fusions. CTLA-4~\(\times\)~PD-L1 was assembled in all three formats,
CTLA-4~\(\times\)~TIGIT and PD-L1~\(\times\)~TIGIT in the two
one-site-per-target formats, and the three CD27 pairs as
\gls{igg}--\gls{scfv} fusions. PD-L1~\(\times\)~TIGIT gave dual-target fits
for all six constructs in each of the formats in which it was assembled, see
\subfigref{fig:bispecific}{c}. Binding affinities were generally comparable
to those of the corresponding parental \glspl{igg}
(\cref{fig:supp_bsab_parental_kd}), indicating that binding
was retained after assembly.

Simultaneous engagement was assessed by sequential-binding \gls{bli}, in
which a construct already bound to the first antigen is exposed to the
second and a further response step indicates that both sites are occupied,
see \subfigref{fig:bispecific}{b}. Each construct was tested in both orders
of antigen addition. Of the 40 dual-target binders, 37 gave a second-antigen
response in both orders and three in a single order, see
\subfigref{fig:bispecific}{d} and \cref{fig:supp_bsab_sequential}.

Reformatting antibodies into bispecifics can compromise their biophysical
properties even when target binding is retained. We therefore assessed
monomer content and nonspecific binding in the 40 dual-binding bispecifics.
Of these, 36 had \(\geq\)\SI{90}{\percent} monomer content as measured by
SEC purity, and 37 met the PAIA-OVA nonspecific-binding criterion, see
\subfigref{fig:bispecific}{e,f}.

These results show that independently designed binding regions can retain
simultaneous target engagement across three bispecific formats without
further optimization of the binding domains. This supports modular antibody
design, allowing target combinations and the number of binding sites to be
varied using independently designed components. The pMHC-directed T-cell
engagers described above build on this principle by linking designed antigen
recognition to selective cell killing.

\Needspace{7\baselineskip}
\subsection{Antibodies can be designed to distinguish closely related
human proteins}
\label{sec:results_specificity}

Selective recognition directs antibody activity towards the intended target
while limiting unwanted binding to related proteins. We used \themodel{} to
design antibodies against seven therapeutically relevant targets: IL-17A,
PD-L1, TGF-\(\beta\)1, CEACAM6, EGFR, EphA2 and CEACAM5. For each target,
high affinity and selectivity against named human family members were
specified as design objectives and controlled directly during design.

\begin{figure}[!tbp]
    \centering
    \includegraphics{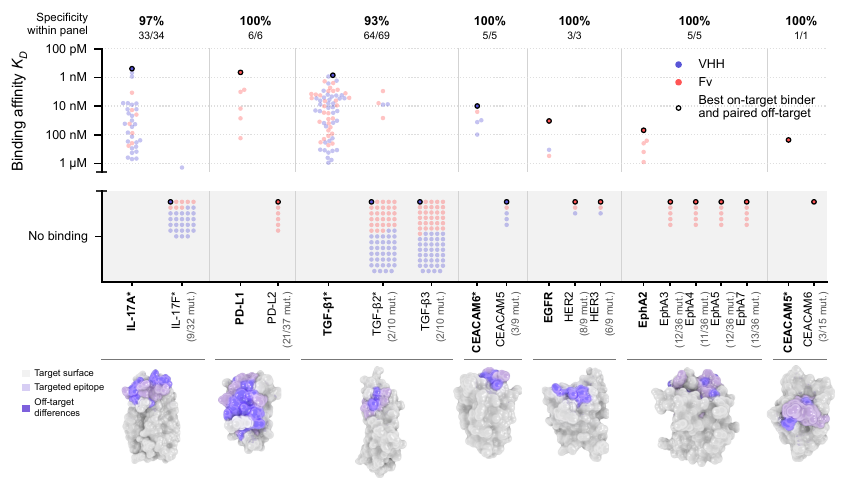}
    \customcaption{\textbf{Designed antibodies distinguish closely
        related human proteins.}
        \gls{spr} measurements of 123 on-target binders across seven specificity
        panels. Bold x-axis labels identify the intended target;
        related homologues
        appear to its right. Top, the fraction of on-target binders
        in each panel
        with no confirmed binding to any tested homologue. Middle,
        binding affinity
        (\kd{}) for \gls{vhh} designs (purple) and \gls{fv} designs tested as
        \glspl{igg} (red), with the strongest on-target binder and its paired
        homologue measurements outlined in black; designs with no
        confirmed binding
        to a homologue are placed in the shaded no-binding band
        rather than assigned
        an affinity. Residue fractions beneath each homologue give the number of
        sequence differences within the region surrounding the design hotspot.
        Bottom, each target surface (light grey) with the targeted
        epitope (light
        purple) and the residues that differ in the corresponding
        homologues (dark
        purple). Asterisks denote apparent affinities potentially influenced by
    avidity.}
    \label{fig:specificity}
\end{figure}

We tested 48 designs per target and format (\gls{vhh} and \gls{igg}) against
the intended target and related off-targets using \gls{spr}. In total, 123
designs bound their intended target with a \kd{} or
\(\mathrm{K}_{\mathrm{D,app}}\) below \SI{1}{\micro\molar}. Of these,
\SI{95}{\percent} (117/123) had no confirmed binding to any tested
homologue, whereas six bound at least one homologue. Selectivity was
complete in five of the seven panels, at 6 of 6 for PD-L1, 5 of 5 for
CEACAM6, 3 of 3 for EGFR, 5 of 5 for EphA2 and 1 of 1 for CEACAM5; the
IL-17A and TGF-\(\beta\)1 panels gave 33 of 34 and 64 of 69, see
\cref{fig:specificity}.

The seven panels span a wide range of local sequence similarity. Within the
region surrounding each design hotspot, the number of residues
distinguishing the target from a homologue ranges from 21 of 37 for PD-L1
against PD-L2 down to three of nine for CEACAM6 against CEACAM5 and two of
ten for TGF-\(\beta\)1 against TGF-\(\beta\)2 and TGF-\(\beta\)3. The
structural panels in \cref{fig:specificity} locate these differing residues
relative to the targeted epitope on each target surface.

Selectivity held across this range. Off-target binding was detected for only
five of 69 TGF-\(\beta\)1 binders, despite TGF-\(\beta\)2 and TGF-\(\beta\)3
each differing from TGF-\(\beta\)1 by two residues at the designed site.
Antibodies designed to distinguish CEACAM5 from CEACAM6 selectively bound
their intended target in both directions. EphA2 binders discriminated four
family members simultaneously, EphA3, EphA4, EphA5 and EphA7, and EGFR
binders discriminated HER2 and HER3.

These results demonstrate zero-shot discrimination between closely related
proteins across a wide range of sequence similarity at the designed site,
extending to pairs separated by two residues.

\Needspace{7\baselineskip}
\subsection{Experimental structures confirm designed binding modes with atomic
accuracy}
\label{sec:results_structures}

Antibody function, specificity and transfer between formats all depend on the
antibody engaging the intended surface of its target in the designed
orientation.
Binding affinity measurements do not report this directly. We
therefore determined
experimental structures of three complexes formed by zero-shot designs, covering
both antibody formats and both structural methods. X-ray
crystallography resolved
a \gls{vhh} bound to 14-3-3\(\beta\) at \SI{2.8}{\angstrom}, and
cryo-EM resolved
\glspl{fab} bound to TIGIT and to somatotropin (SOMA) at \SI{2.8}{\angstrom}
and \SI{3.3}{\angstrom}, respectively (\cref{fig:supp_cryoem_validation}).
Designed \gls{fv} regions were expressed as
\glspl{fab} for structure determination. The three designs bound with \kd{}
values of \SI{7}{\nano\molar}, \SI{2.3}{\nano\molar} and
\SI{0.4}{\nano\molar} (\cref{fig:structures}).

\begin{figure}[!tbp]
    \centering
    \includegraphics[width=\linewidth,height=0.8\textheight,keepaspectratio]{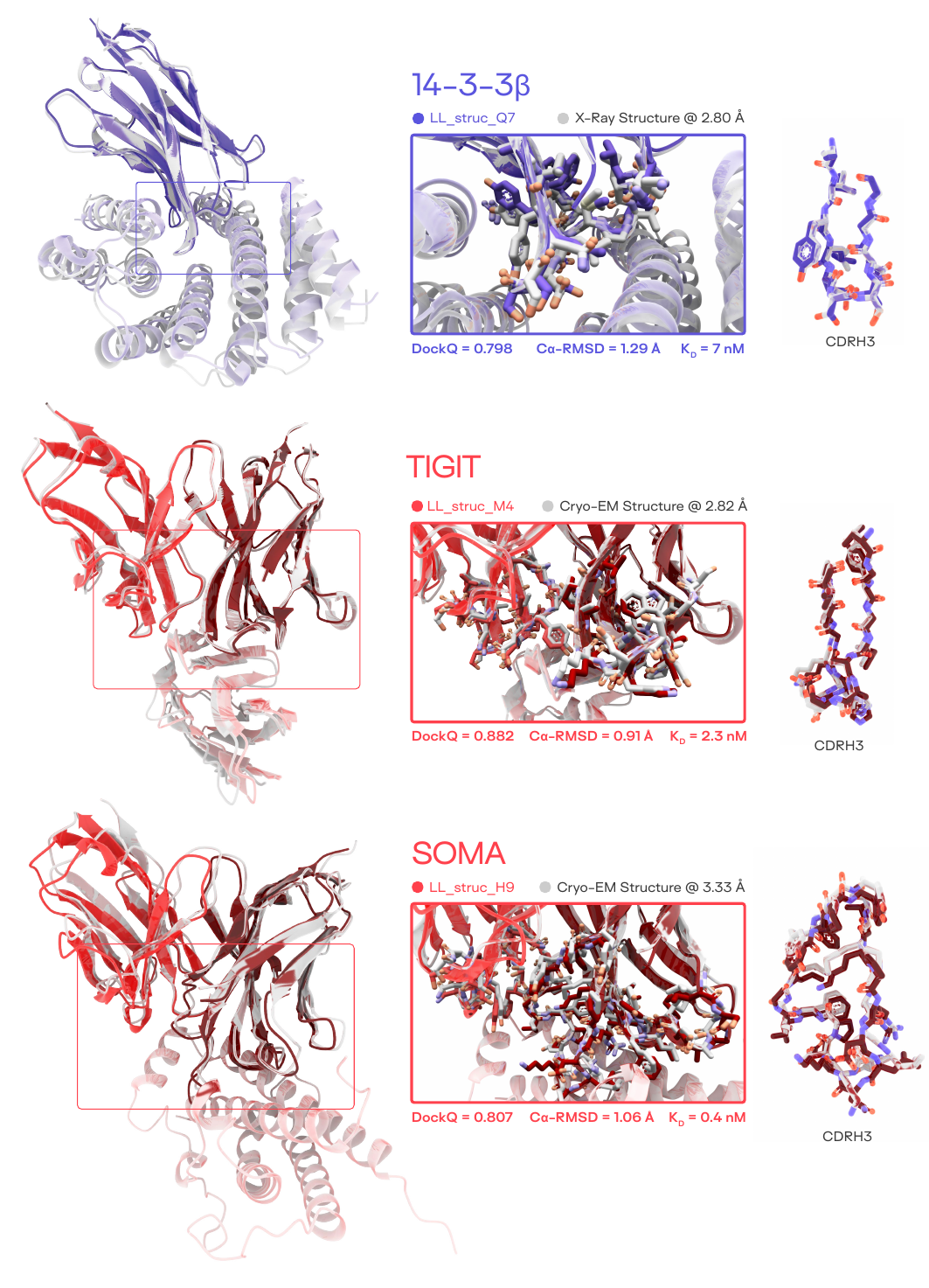}
    \customcaption{\textbf{Experimental structures confirm designed binding
        modes with atomic accuracy.}
        Design models (coloured; \gls{vhh} purple, \gls{fab} red) superposed on
        experimental structures (grey): the 14-3-3\(\beta\)--\gls{vhh} X-ray
        structure at \SI{2.8}{\angstrom} (top, \texttt{LL\_struc\_Q7}), and the
        TIGIT--\gls{fab} (middle, \texttt{LL\_struc\_M4}) and SOMA--\gls{fab}
        (bottom, \texttt{LL\_struc\_H9}) cryo-EM structures at
        \SI{2.8}{\angstrom}
        and \SI{3.3}{\angstrom}. Left, the full complex, with the boxed region
        marking the antibody--target interface. Centre, the interface enlarged
        to show side-chain conformations. Right, \gls{cdrh3}. Each
        row reports the
        DockQ score, the \ca{} RMSD between design and experiment, and the
        measured binding affinity (\kd{}). \ca{} RMSDs were calculated over
        matched antigen and antibody variable-region \ca{} atoms after a
        single unweighted rigid-body least-squares fit of the same atoms,
        without outlier rejection; corresponding RMSDs over matched heavy
        atoms were \SI{1.5}{\angstrom}, \SI{1.2}{\angstrom} and
        \SI{1.6}{\angstrom}. Experimental
        validation and refinement statistics are given in
    \cref{fig:supp_cryoem_validation,tab:supp_xray_stats,tab:supp_cryoem_stats}.}
    \label{fig:structures}
\end{figure}

The experimental structures closely matched the design models. \ca{}
root-mean-square deviations (RMSDs) between design and experiment were
\SI{1.3}{\angstrom} for 14-3-3\(\beta\), \SI{0.9}{\angstrom} for TIGIT and
\SI{1.1}{\angstrom} for SOMA, calculated over matched antigen and antibody
variable-region atoms. DockQ scores were 0.80, 0.88 and 0.81, near or above the
conventional high-quality cutoff of 0.80~\autocite{basu2016dockq}.
In each complex the designed antibody occupied the intended epitope in the
designed orientation.

The structures also support agreement at the antibody--target interface,
including the overall \gls{cdrh3} conformations
(\cref{fig:structures}). \gls{cdrh3} is generated
\denovo{} and is the least constrained region of the design, so its recovery in
the experimental structures indicates that the specific contacts modelled at the
interface were realized experimentally.

Together, these structures establish that \themodel{} places designed antibodies
at the intended epitope with atomic accuracy across both \gls{vhh} and \gls{fab}
formats, and that design models are accurate enough to guide subsequent
engineering. They add three complexes to the small set of \denovo{} designed
antibodies for which experimental structures have been
reported~\autocite{bennett2026atomically,chai2025drug,nabla2026pmhc,levine2026origin,millefragoso2026efficient}.

\Needspace{7\baselineskip}
\subsection{Zero-shot antibody design achieves a
    \texorpdfstring{\SI{100}{\percent}}{100\%} target-level hit rate
across 24 therapeutic targets}
\label{sec:results_benchmark}

To measure how reliably \themodel{} generates binders across a broad target
set, we assembled a panel of 24 proteins with established or emerging
therapeutic relevance. The panel spans immune receptors and checkpoints,
cell-surface antigens, a GPCR, and cytokines and growth factors, and is
stratified by structural precedent, covering targets with antibody--target
complexes in the \gls{pdb}, targets with no antibody--target complex, targets
with no protein--target complex of any kind, and epitopes without structural
precedent. We tested a single 96-well plate of designs per target in each of the
\gls{vhh} and \gls{igg} formats, and measured binding affinities by \gls{spr}.

\begin{figure}[p]
    \centering
    \includegraphics[width=\linewidth,trim=0pt 0pt 0pt
    6pt,clip]{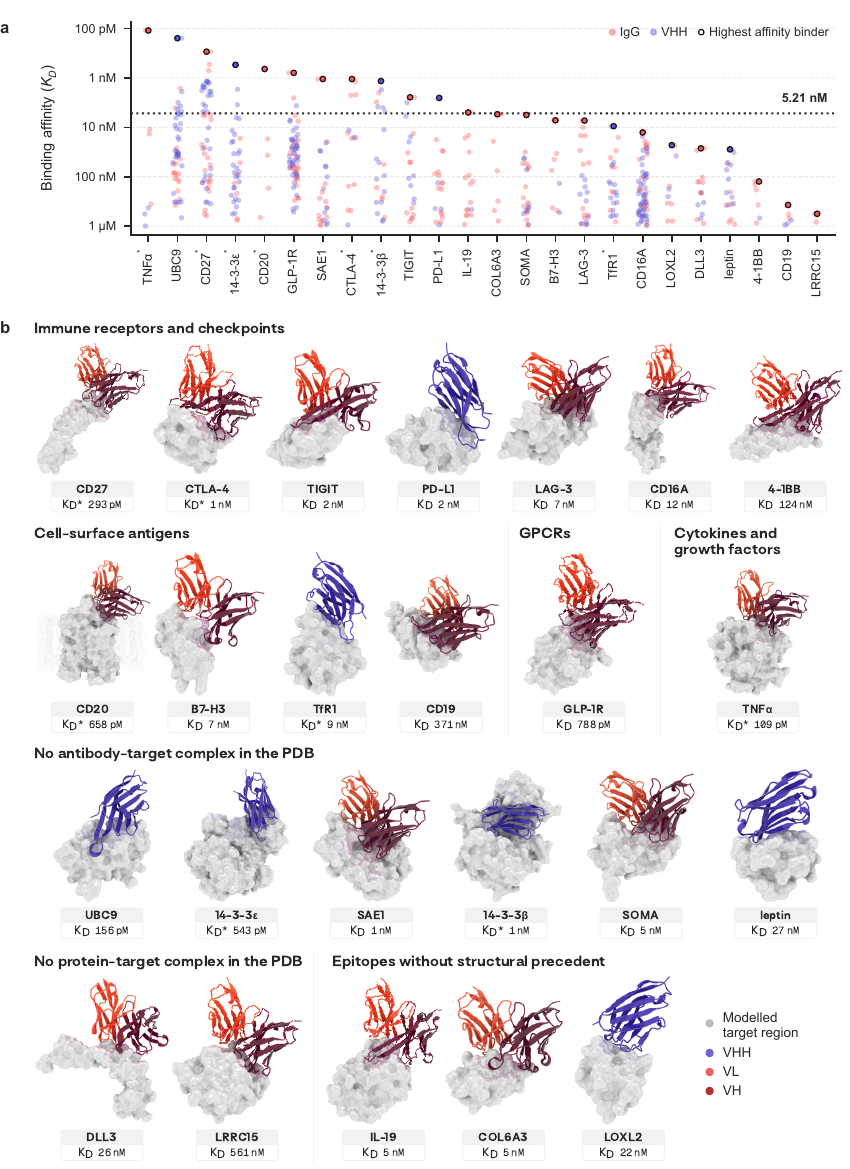}
    \fullpagecaption{fig:benchmark}{!t}{Zero-shot antibody
            design achieves a 100\% target-level hit rate across 24 therapeutic
        targets.}{
        Designs were tested in a single 96-well plate per target and format.
        \textbf{a},~Binding affinities (\kd{}) measured by \gls{spr} for all
        confirmed binders, with \gls{igg} designs in red and \gls{vhh} designs
        in purple; black outlines mark the highest-affinity binder for each
        target. The dotted line marks the median best affinity per target,
        \SI{5.21}{\nano\molar}.
        \textbf{b},~One designed complex per target shown with its measured
        affinity, grouped by target class and by structural precedent.
        Designed \gls{vhh} is shown in purple and designed \(V_\mathrm{H}\)
        and \(V_\mathrm{L}\) in dark and light red, with the modelled target
        region in grey. Asterisks denote apparent affinities potentially
        influenced by avidity. An antibody--COL6A3
        structure~\autocite{levine2026origin}
        became available after the model's
        training cutoff and was not known to us when the COL6A3 design
    campaign began.}
\end{figure}

\themodel{} produced binders with \kd{}~\textless~\SI{1}{\micro\molar} for
all 24 targets, a \SI{100}{\percent} target-level hit rate. Binders with
\kd{}~\textless~\SI{100}{\nano\molar} were obtained for 21 of 24 targets,
and the median best affinity per target was \SI{5.21}{\nano\molar}. Six
targets yielded sub-nanomolar binders, including UBC9 at \SI{156}{\pico\molar}
and the GPCR GLP-1R at \SI{788}{\pico\molar}, together with apparent affinities
of \SI{109}{\pico\molar} for TNF\(\alpha\), \SI{293}{\pico\molar} for CD27
and \SI{658}{\pico\molar} for CD20 where avidity may contribute. Binder-level
hit rates ranged from \SI{1.6}{\percent} to \SI{56}{\percent} across
targets. For 21 of 24 targets,
both \gls{vhh} and \gls{igg} designs yielded submicromolar binders directed
at the same epitope region, allowing the antibody format to be chosen according
to the intended application (\cref{fig:benchmark}). Primary benchmark
affinities were measured by Carterra \gls{htspr}; orthogonal Biacore 8K
sensorgrams for a representative subset of binders are shown in
\cref{fig:supp_benchmark_spr}.

Binders were obtained at each level of structural precedent. For the six
targets with no antibody--target complex in the \gls{pdb}, affinities reached
\SI{156}{\pico\molar} for UBC9 and an apparent \SI{543}{\pico\molar} for
14-3-3\(\epsilon\). For the two targets with no protein--target complex of any
kind, design proceeded from predicted structures and gave
\SI{26}{\nano\molar} for DLL3 and \SI{561}{\nano\molar} for LRRC15. Three
campaigns targeted epitopes without structural precedent and gave
\SI{5}{\nano\molar} for IL-19, \SI{5}{\nano\molar} for COL6A3 and
\SI{22}{\nano\molar} for LOXL2.

Three campaigns allow comparison with previously reported results. For
TNF\(\alpha\), a clinically validated target in inflammatory disease,
high-affinity \denovo{} antibodies have previously been obtained through
large-scale yeast-display screening~\autocite{nabla2025jam}; \themodel{}
produced an antibody with an apparent \kd{} of \SI{109}{\pico\molar} from a
single plate of designs. For COL6A3, the best \kd{} was
\SI{5}{\nano\molar} without affinity maturation, a step previously used to
improve initially micromolar binding to this
target~\autocite{levine2026origin}. For DLL3, design from a predicted target
structure gave a best \kd{} of \SI{26}{\nano\molar}, with no experimental
structure of the target available at the time of design.

Together, these results establish that \themodel{} generates submicromolar
binders for all 24 targets from a single plate of designs per target and
format, including targets and epitopes without structural precedent. Reliable
binder generation at this scale allows the functional and specificity campaigns
described above to begin from small, targeted candidate panels.

\section[Discussion]{Discussion}
\label{sec:discussion}

Turning an antibody into a clinical candidate currently requires lengthy cycles
of experimental optimization to jointly achieve function, developability and
safety.
The ultimate goal of computational design is to meet these demands from the
outset and deliver human-ready molecules. \themodel{} is a step towards that
goal.

\themodel{} extends zero-shot antibody design to challenging therapeutic
targets and formats. We demonstrate its capabilities through functional assays
as well as measurements of binding. Designed antibodies act as GPCR agonists
and antagonists and inhibit the Kv1.3 ion channel. They discriminate a KRAS
neoantigen from its wild-type counterpart, which differs by only a single amino
acid, driving selective T-cell killing of mutant-peptide-loaded cells at
picomolar concentrations. Independently designed binding regions also
retain simultaneous engagement when assembled into bispecifics. These
capabilities rest on a step change in the
precision and reliability of atomistic design, evidenced by three
experimental structures that match the designed complexes to atomic
accuracy and a \SI{100}{\percent} target-level hit rate across 24 therapeutic
targets. Each result could provide a starting point for a medicine:
\textmu OR agonism for antibody-based analgesia~\autocite{matthes1996loss},
Kv1.3 inhibition for autoimmune and inflammatory
disease~\autocite{tarcha2017safety},
mutant-selective pMHC recognition for immunotherapy against
intracellular cancer drivers~\autocite{douglass2021bispecific}, and modular
bispecific assembly for cancer therapies that distinguish tumour cells from
healthy tissue through combinations of
cell-surface markers~\autocite{klein2024present}.

These results establish capabilities in biochemical and cellular
settings. They do not yet establish efficacy and safety in a living
system. The pMHC experiments used peptide-loaded cells, so
recognition and killing of tumour cells presenting endogenous antigen
at physiological density remains to be shown, and pharmacokinetics,
broader cross-reactivity and \invivo{} activity remain to be
evaluated. More fundamentally, \themodel{} offers rational control
over activity and specificity, but not yet over the other properties
that determine whether a molecule becomes a drug, such as toxicity
and immunogenicity. Extending computational design to these
properties will require
further algorithmic advances alongside the large-scale, standardized
data needed to learn them, so that they can be built into generation
rather than applied as filters after the fact.

Some of these properties may remain difficult to reach by design.
Immunogenicity in particular has no reliable computational stand-in,
and the definitive readouts come from human exposure, which is
strictly regulated and does not
scale. For such properties,
computational design will narrow the search and raise the quality of
candidates. All results reported here are preclinical, with animal
studies and clinical trials remaining ahead.

\themodel{} is available on the \llplatform{}, where it can be
directed through \theagent{}~\autocite{ly}, our drug design agent,
allowing design campaigns to be specified in natural language and run
at scale. Early external work already points to the value of this
access: researchers have incorporated platform-designed binders into
CAR-T cells that killed tumour cells \invitro{} and advanced them to
animal studies, and another group has demonstrated functional
ion-channel inhibition by designed
nanobodies~\autocite{kohl2026latent}. We expect the clearest evidence
of impact to come from the growing body of work produced by our
users and collaborators, adding to these early examples.

We are deploying \themodel{} responsibly. Access is granted through
application review and paired with safeguards in the model and the
platform that screen for potentially harmful use, and we remain in
active dialogue with government and regulatory institutions on the
responsible use of generative protein design. Capabilities of this
kind carry responsibilities as well as benefits, and we intend to
meet them as the technology advances.

Bringing \themodel{} into autonomous design campaigns and
experimental programmes worldwide marks a further step towards a
future in which designing a medicine is an act of specification
rather than discovery, delivering antibodies ready for use in humans.

\FloatBarrier
\begin{samepage}
    \section*{Contributors}
    Daniella Pretorius, Simon Mathis, Rebecca Bartke-Croughan, Amir Motmaen,
    Bridget Li, Rokas Elijošius, James Vuckovic, Jonathan
    Crabbé\textsuperscript{*},
    Henry Kenlay, Prasanth Kumar, Akshay Subramanian, Alex Bridgland, David Li,
    Mária Vlachynská, Oliver Turnbull, Ward Haddadin, Sean Thompson,
    Jake Vikoren,
    Alexander W. R. Nelson, Aishaini Puvanendran, Amedra Basgaran, Paul
    F. Jaeger\textsuperscript{**},
    Simon A. A. Kohl\textsuperscript{**,\dag}

    \noindent
    \begin{tabular}{@{}r@{\ }l@{}}
        \textsuperscript{**} & Equal contributions. \\
        \textsuperscript{*} & Work done while at Latent Labs. \\
        \textsuperscript{\dag} & Corresponding author. E-mail:
        \href{mailto:simon@latentlabs.com}{\texttt{simon@latentlabs.com}}.
    \end{tabular}
\end{samepage}

\paragraph{Author contributions}

\textbf{Conceptualization and team leadership:} S.A.A.K. conceived the research
direction with contributions from A.W.R.N., D.P., P.F.J. and S.M. The
project was led
by P.F.J. and D.P. with contributions from S.A.A.K. A.Ba. and A.P.
contributed to
programme coordination and project delivery.

\textbf{Machine learning development:} R.E., J.C., J.V., S.M., B.L. and H.K.
developed \themodel{} with contributions from O.T., A.S., P.F.J.,
W.H. and J.Vi. A.B.,
J.V. and S.M. developed and maintained computational infrastructure for model
training and evaluation. S.A.A.K. provided guidance on machine learning methods.

\textbf{Computational design and evaluation:} D.P. led computational antibody
design workflows with contributions from A.M., B.L., H.K., J.V., P.F.J., R.E.,
S.T. and S.M.

\textbf{Experimental validation:} R.B.C. and D.P. oversaw internal and external
experimental validation. R.B.C., A.M. and P.K. conducted internal experiments
and contributed to experimental design. R.B.C., D.P. and A.M. managed external
laboratory partnerships.

\textbf{Writing and figures:} P.F.J. and D.P. coordinated manuscript
preparation.
P.F.J. wrote the manuscript with contributions from S.A.A.K., D.P., R.B.C.,
A.M. and P.K.
D.P., M.V. and D.L. prepared the figures with contributions from A.B., H.K.,
S.M., P.F.J., S.A.A.K., R.B.C., A.M. and P.K.
B.L., D.P. and H.K. reviewed and revised the manuscript.

All authors contributed to the work and approved the final manuscript.

\paragraph{Competing interests}
All authors have contributed as employees, contractors or advisors of
Latent Labs Technologies Inc. or Latent Labs Limited.

\paragraph{Acknowledgements}
We thank Jess Valdez for communications around the launch. We thank Sebastian
Schmon, Sven Over and Ivan Grishin for their contributions to model serving and
the Latent Labs platform, and Ivan Grishin for his help with launch visuals. We
also thank Zhe Sang, Christian Schellhaas and Santiago Mille Fragoso for their
feedback on the manuscript.

\printbibliography

\clearpage
\endgroup

\clearpage
\section*{Supplementary Information}
\addcontentsline{toc}{section}{Supplementary Information}

\setcounter{subsection}{0}
\renewcommand{\thesubsection}{S\arabic{subsection}}
\renewcommand{\theHsubsection}{supplementary.\arabic{subsection}}
\setcounter{table}{0}
\renewcommand{\thetable}{S\arabic{table}}
\renewcommand{\theHtable}{supplementary.\arabic{table}}
\setcounter{figure}{0}
\renewcommand{\thefigure}{S\arabic{figure}}
\renewcommand{\theHfigure}{supplementary.\arabic{figure}}
\setcounter{secnumdepth}{4}

Commercially obtained antigens are listed in \cref{tab:supp_antigens}.
Protein production, binding measurements, functional assays and structural
characterization are described below.

\subsection{Supplementary figures}
\label{sec:supp_figures}

\begin{figure}[H]
    \centering
    \includegraphics[width=\linewidth,height=0.65\textheight,keepaspectratio]{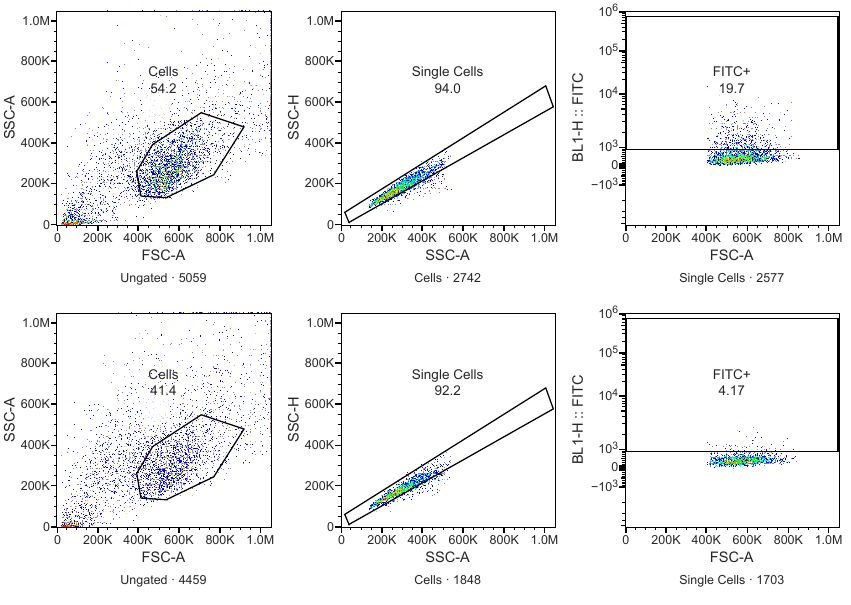}
    \customcaption{\textbf{Representative flow cytometry plots for
        the on-cell binding assay.}
        Both rows use the same antibody design. Top: on-target transfection.
    Bottom: off-target transfection.}
    \label{fig:supp_membrane_representative_flow}
\end{figure}

\begin{figure}[H]
    \centering
    \includegraphics[width=\linewidth]{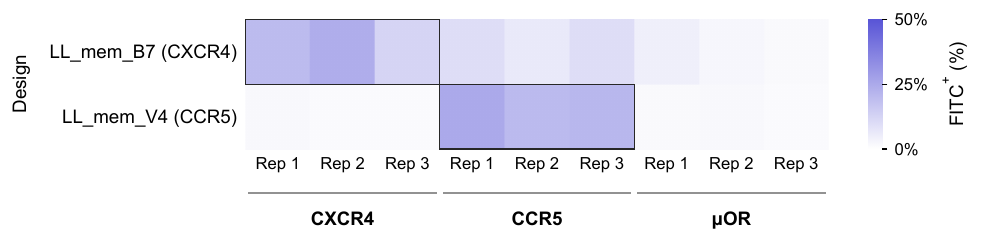}
    \customcaption{\textbf{On-cell binding of two representative designs.}
        Binding was assessed as described in \cref{sec:supp_cell_binding}.
        Each cell shows the percentage of singlet-gated, FITC-positive cells
        in one replicate. Black outlines mark the three replicates for each
    design's intended target.}
    \label{fig:supp_ht_binding_specificity}
\end{figure}

\begin{figure}[H]
    \centering
    \includegraphics[width=\linewidth,height=0.65\textheight,keepaspectratio]{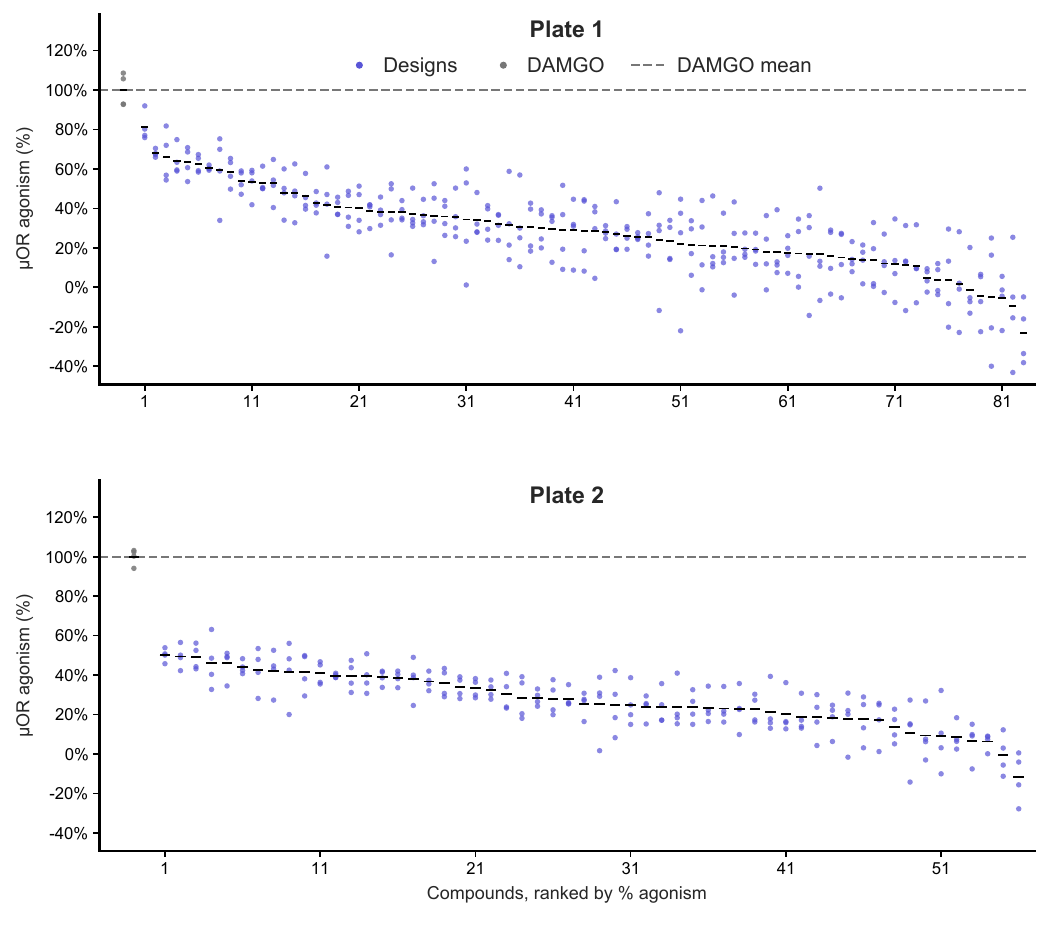}
    \customcaption{\textbf{Single-dose \textmu-opioid receptor (\textmu OR)
        cAMP agonist screen of \themodel{} designs across two plates.}
        \textmu OR agonism (\%) in the cell-based cAMP agonist assay, with
        designs ranked from highest to lowest mean agonism within each plate
        (plate~1, top; plate~2, bottom). Purple points show each design's four
        technical replicates and grey points the DAMGO peptide positive-control
        wells; the dashed line marks the DAMGO mean. Agonism is normalized so
        that \SI{100}{\percent} is the mean of the DAMGO positive control and
        \SI{0}{\percent} is forskolin alone, without agonist. Hits selected from
        this screen were advanced to the concentration--response measurements in
    \cref{fig:native_membrane}.}
    \label{fig:supp_oprm1_agonist_screen}
\end{figure}

\begin{figure}[H]
    \centering
    \includegraphics{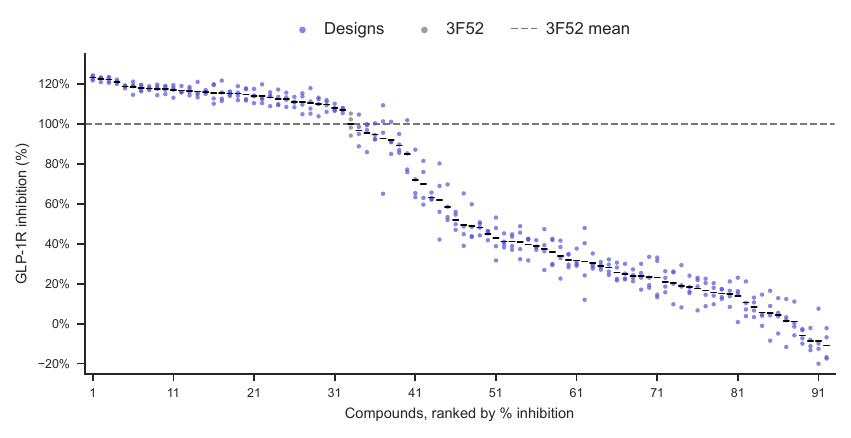}
    \customcaption{\textbf{Single-dose GLP-1R cAMP antagonist screen of
        \themodel{} designs.}
        Designs were assayed on the antagonist plate at a nominal
        concentration of \SI{100}{\micro\gram\per\milli\litre} against a
        \SI{0.1}{\nano\molar} GLP-1-Fc challenge, in four technical replicates
        (purple points; black dashes, per-design means), and ranked by mean
        percentage inhibition. Three designs were tested at lower
        concentrations: 81, 56 and \SI{33}{\micro\gram\per\milli\litre}.
        Inhibition is expressed relative to the vehicle-plus-challenge mean
        (\SI{0}{\percent}) and the mean of the positive-control antibody
        3F52~\autocite{hennen2016structural} (\SI{100}{\percent}; grey points,
        3F52 wells; grey dashed line, 3F52 mean). Mean inhibition exceeded the
    3F52 mean for 32 of 91 designs.}
    \label{fig:supp_glp1r_antagonist_screen}
\end{figure}

\begin{figure}[H]
    \centering
    \includegraphics[width=\linewidth,height=0.65\textheight,keepaspectratio]{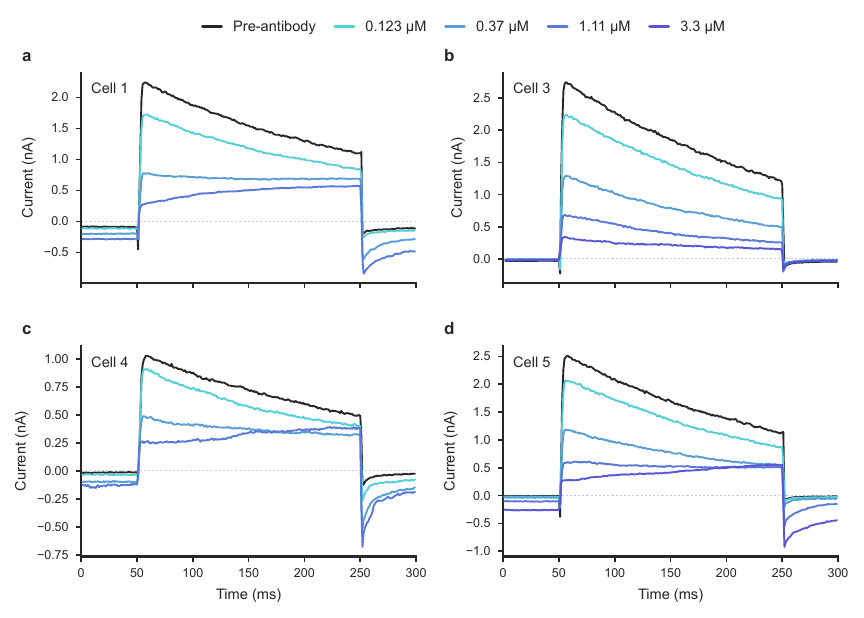}
    \customcaption{\textbf{Kv1.3 current traces for
        \texttt{LL\_mem\_F7} in HEK cells.}
        Each panel shows currents recorded from one cell before antibody
    addition (black) and at four antibody concentrations (coloured traces).}
    \label{fig:supp_prot223603_traces}
\end{figure}

\begin{figure}[H]
    \centering
    \includegraphics[width=\linewidth,height=0.65\textheight,keepaspectratio]{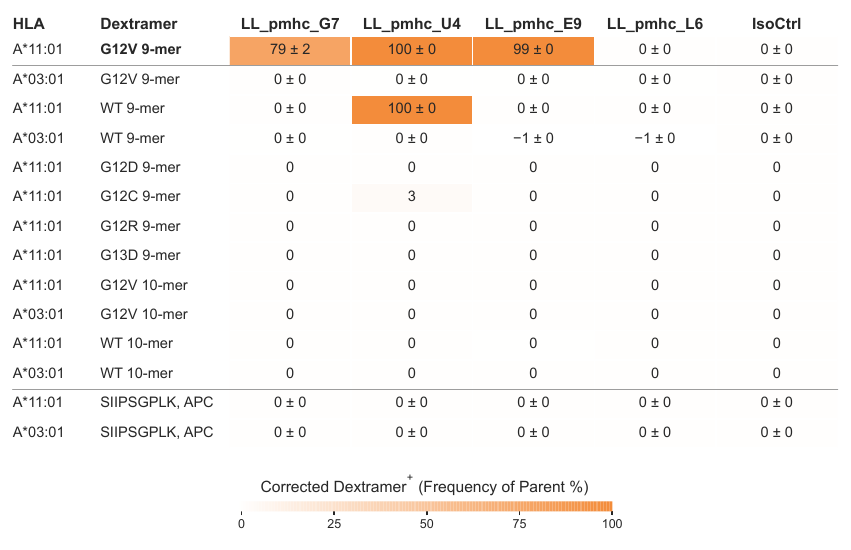}
    \customcaption{\textbf{iCAPS binding screen specificity panel across
        multiple KRAS G12V-related neoantigens.}
        Dextramer-positive frequency of parent among IgG-positive,
        singlet-gated cells is shown for LL\_pmhc\_G7, LL\_pmhc\_U4,
        LL\_pmhc\_E9, LL\_pmhc\_L6 and the isotype
        control. LL\_pmhc\_L6 is the parental antibody framework used in the
        design pipeline and shows no pre-existing binding to any of the targets.
        Signal is corrected by subtracting the frequency in the matched
        isotype control and shown as percentage points. Mean and SD are shown
    where two technical wells were available (\(n=1\) independent experiment).}
    \label{fig:supp_pmhc_off_target}
\end{figure}

\begin{figure}[H]
    \centering
    \includegraphics[width=\linewidth,height=0.65\textheight,keepaspectratio]{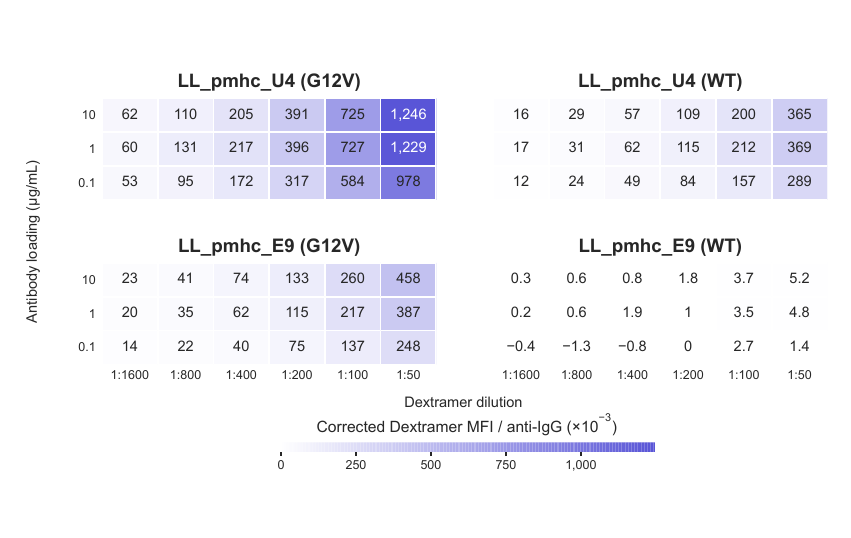}
    \customcaption{\textbf{Antibody loading and target concentration double
        titration experiment with iCAPS.}
        KRAS G12V and wild-type \hla{A*11:01} dextramers were each titrated at
        six twofold dilutions and three antibody loading
        concentrations. Within IgG-positive
        singlets, the matched no-dextramer median fluorescence intensity (MFI)
        was subtracted from the PE dextramer MFI and the difference was divided
        by the DyLight 405 anti-IgG MFI. See
        \subfigref{fig:supp_pmhc_representative_flow}{a} for the gates
    (\(n=1\) independent experiment).}
    \label{fig:supp_pmhc_binding_titration}
\end{figure}

\begin{figure}[H]
    \centering
    \includegraphics[width=\linewidth,height=0.65\textheight,keepaspectratio]{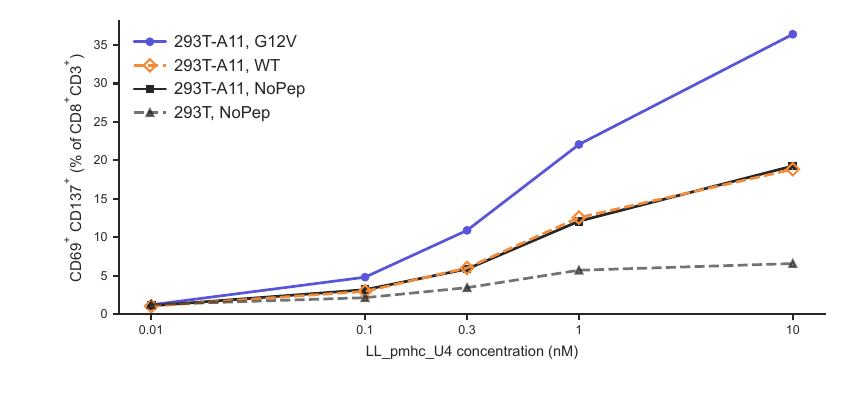}
    \customcaption{\textbf{CD8\textsuperscript{+} T-cell surface activation
        marker measurement for LL\_pmhc\_U4.}
        Donor 7 CD8\textsuperscript{+} T cells were co-cultured with 293T-A11
        presenters pulsed with KRAS G12V or wild-type peptide, or with unpulsed
        293T-A11 or parental 293T cells. Points show the fraction of live
        CD3-positive, CD8-positive singlets expressing both CD69 and CD137
        measured by flow cytometry. See
        \subfigref{fig:supp_pmhc_representative_flow}{b}
    for the gates (\(n=1\)).}
    \label{fig:supp_pmhc_cd8_activation}
\end{figure}

\begin{figure}[H]
    \centering
    \includegraphics[width=\linewidth]{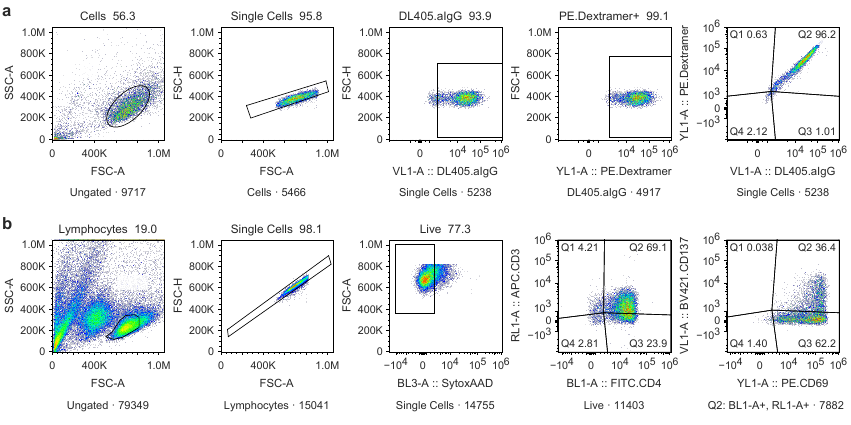}
    \customcaption{\textbf{Flow cytometry gating strategy and representative
        plots.} \textbf{a}, iCAPS serial gating strategy.
        \textbf{b}, CD8\textsuperscript{+} T-cell activation co-culture gating
    strategy.}
    \label{fig:supp_pmhc_representative_flow}
\end{figure}

\begin{figure}[H]
    \centering
    \includegraphics[width=\linewidth,trim=55bp 0bp 0bp
    0bp,clip]{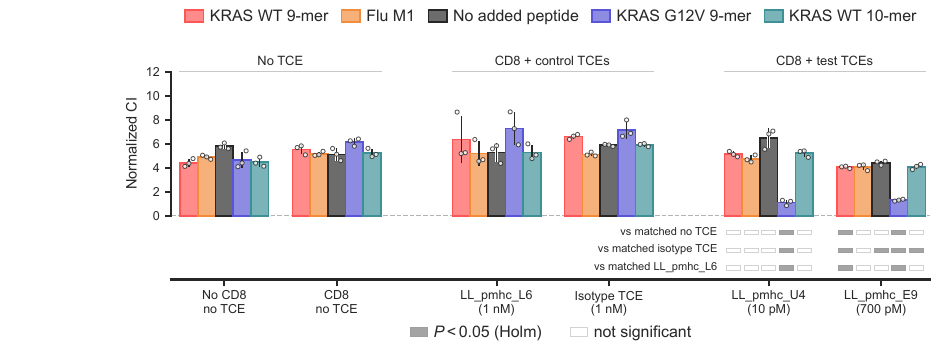}
    \customcaption{\textbf{Peptide specificity of KRAS-directed TCEs.}
        At \SI{36}{\hour}, LL\_pmhc\_U4 (\SI{10}{\pico\molar}) and
        LL\_pmhc\_E9 (\SI{700}{\pico\molar}) both reduced normalized cell
        index most strongly in 293T-A11 cells loaded with the KRAS G12V 9-mer.
        With the wild-type 9-mer, only LL\_pmhc\_E9 showed a significant
        reduction relative to all three peptide-matched controls. Points show
        individual wells and bars show mean \(\pm\) SD (\(n=3\) technical
        replicates). Filled tiles mark significant comparisons with the
    indicated control (ANOVA, Holm-adjusted \(P<0.05\)).}
    \label{fig:supp_pmhc_matched_controls}
\end{figure}

\begin{figure}[H]
    \centering
    \includegraphics{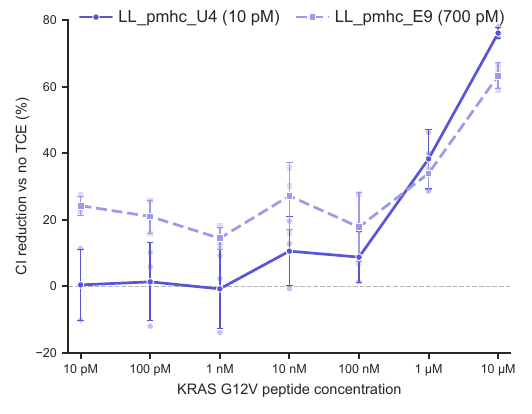}
    \customcaption{\textbf{Dependence of T-cell engager activity on KRAS
        G12V peptide loading.}
        We titrated the KRAS G12V 9-mer on 293T-A11 cells in tenfold steps
        from \SI{10}{\pico\molar} to \SI{10}{\micro\molar} and added
        CD8\textsuperscript{+} T cells at a 10:1 effector-to-target ratio.
        With LL\_pmhc\_U4 fixed at \SI{10}{\pico\molar} or LL\_pmhc\_E9
        at \SI{700}{\pico\molar}, both engagers showed their largest mean
        responses at the two highest peptide loadings (\SI{1}{\micro\molar}
        and \SI{10}{\micro\molar}). The response was measured at
        \SI{36}{\hour} after CD8 addition as the reduction in normalized
        cell index relative to the mean of peptide-matched no-engager wells.
        Points show individual wells, lines connect means, and error bars
    show SD across three technical replicates from one donor.}
    \label{fig:supp_pmhc_g12v_titration}
\end{figure}

\clearpage
\begin{figure}[H]
    \centering
    \includegraphics{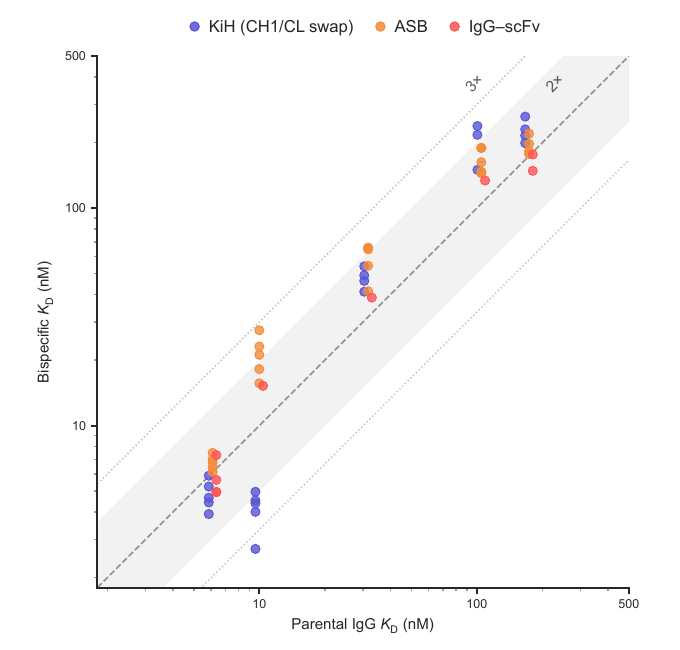}
    \customcaption{\textbf{Comparison of bispecific and parental \gls{igg}
        binding affinities across formats.}
        Same-campaign \gls{bli} affinities (\kd{}) for the 40
        dual-target-binding bispecific constructs (\cref{fig:bispecific})
        versus their parental \glspl{igg}, plotted per arm for arms with
        parental \kd{}~\(\le\)~\SI{500}{\nano\molar}. Dashed line, 1:1 parity;
        grey band, twofold; dotted lines, threefold. Measurements for one PD-L1
        arm had lower kinetic fit quality, and CD27 arms without same-campaign
    parental \gls{bli} are omitted.}
    \label{fig:supp_bsab_parental_kd}
\end{figure}

\clearpage
\begin{figure}[H]
    \centering
    \includegraphics{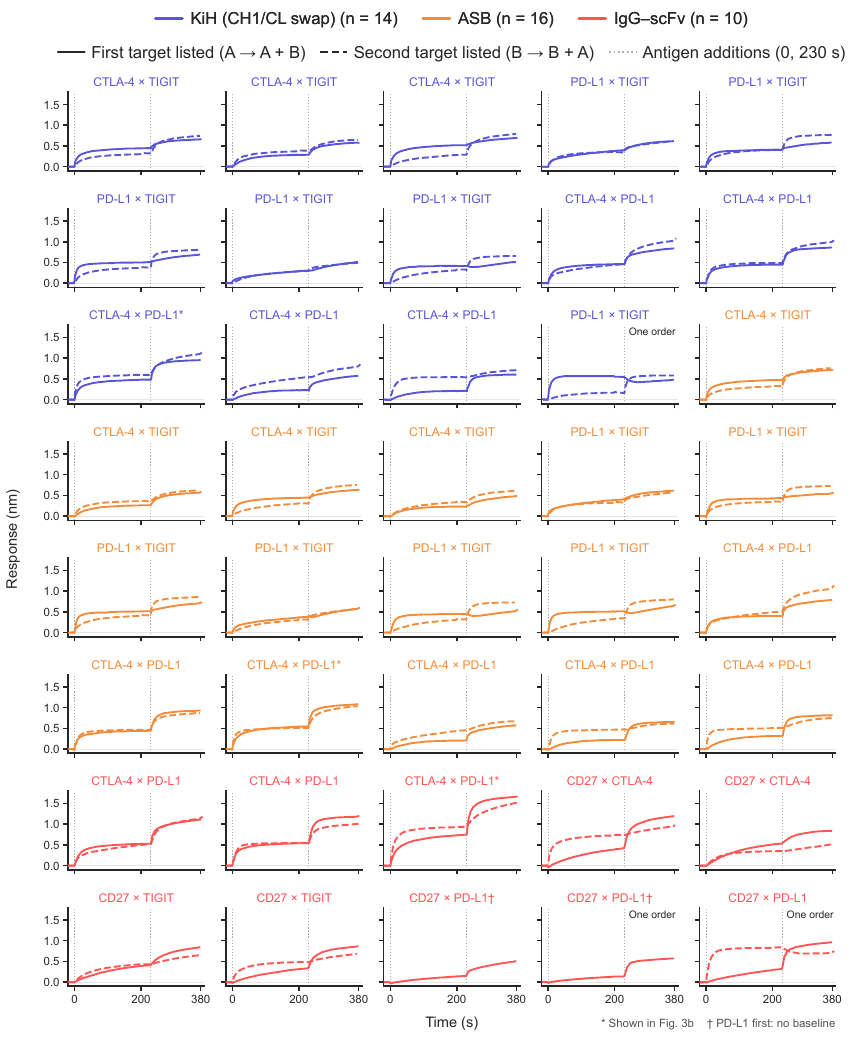}
    \customcaption{\textbf{Sequential-binding \gls{bli} sensorgrams for all 40
        dual-target-binding bispecific constructs.}
        Sensorgrams for the 40 bispecific constructs with dual-target affinity
        fits (\cref{fig:bispecific}), grouped by format and measured as
        described in \cref{sec:supp_bispecific_assays}. ASB, arm-swap bispecific
        \gls{igg}. Each panel shows both
        antigen-addition orders for one construct, where A and B are the
        targets listed in the panel title. Within each format, constructs with
        a positive second-step response (\(>\)\SI{0}{\nano\metre}) in both
        orders (37/40) precede those positive in one order only
        (labelled ``One order''; 3/40). Asterisks mark the three
        CTLA-4~\(\times\)~PD-L1 constructs in \subfigref{fig:bispecific}{b};
        daggers mark two CD27~\(\times\)~PD-L1 \gls{igg}--\gls{scfv} constructs
    whose PD-L1-first traces lacked a valid baseline and are omitted.}
    \label{fig:supp_bsab_sequential}
\end{figure}

\clearpage
\begin{figure}[H]
    \centering
    \includegraphics[width=\linewidth,height=0.65\textheight,keepaspectratio]{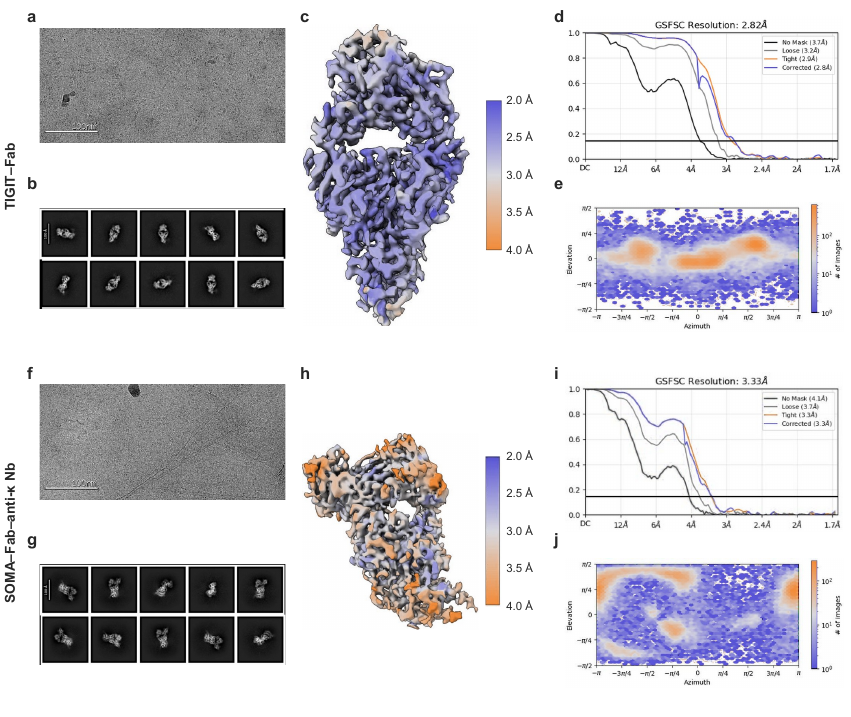}
    \customcaption{\textbf{Cryo-EM data processing, map resolution
            and directional
            validation for TIGIT--Fab (LL\_struc\_M4;
            \textbf{a}--\textbf{e}) and
            SOMA--Fab--anti-\(\kappa\) nanobody (LL\_struc\_H9;
        \textbf{f}--\textbf{j}).} \textbf{a}, \textbf{f}, Representative
        high-magnification micrographs (105,000\texttimes{}; scale bars,
        \SI{100}{\nano\metre}). \textbf{b}, \textbf{g}, Reference-free
        two-dimensional class averages (scale bars, \SI{100}{\angstrom}).
        \textbf{c}, \textbf{h}, cryoSPARC local-resolution cryo-EM density maps
        coloured from \SI{2.0}{\angstrom} (violet) to
        \SI{4.0}{\angstrom} (orange).
        \textbf{d}, \textbf{i}, Gold-standard Fourier shell correlation (GSFSC)
        curves giving corrected resolutions at FSC~=~0.143 of
        \SI{2.82}{\angstrom} for TIGIT--Fab (66,826 final particles from 9,636
        micrographs) and \SI{3.33}{\angstrom} for SOMA--Fab--anti-\(\kappa\)
        nanobody (30,975 final particles from 9,576 micrographs). \textbf{e},
        \textbf{j}, Viewing-direction distributions (posterior precision
        directional plots). In the TIGIT--Fab dataset, the anti-\(\kappa\)
        nanobody included in sample preparation was unresolved in density and
    omitted from the three-chain atomic model.}
    \label{fig:supp_cryoem_validation}
\end{figure}

\clearpage
\begin{figure}[H]
    \centering
    \includegraphics[width=\linewidth,height=0.84\textheight,keepaspectratio]{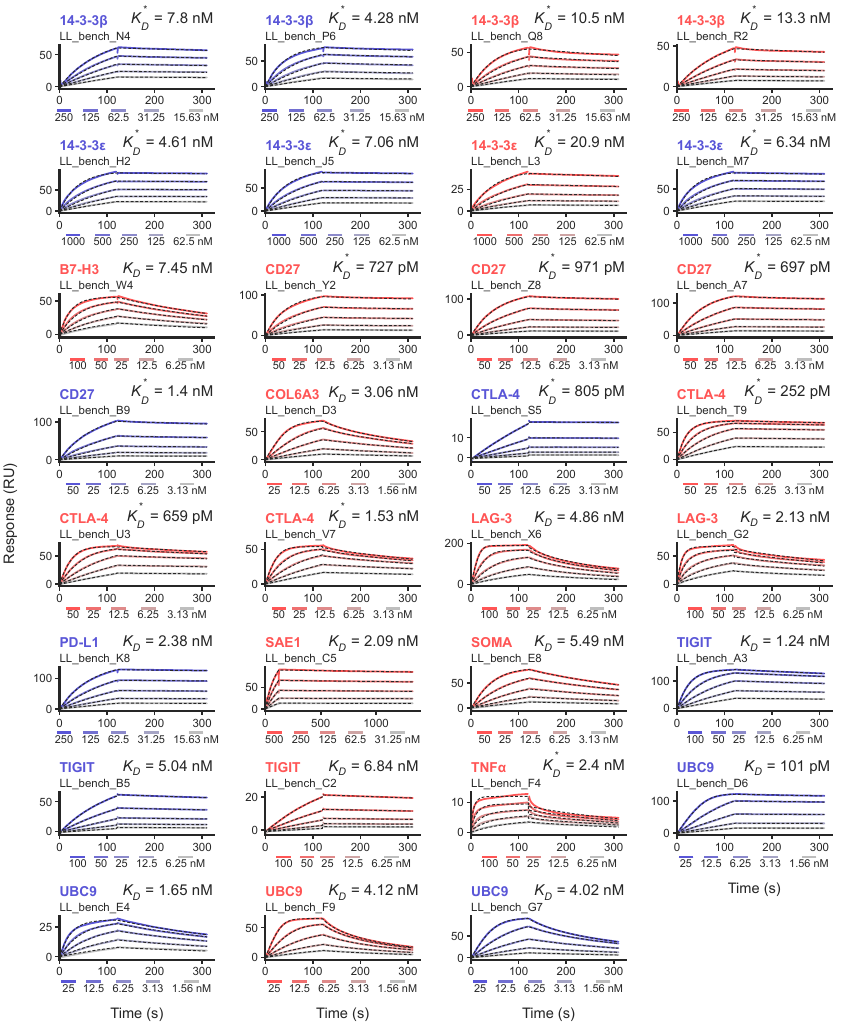}
    \customcaption{\textbf{Biacore sensorgrams for representative binders.}
        Orthogonal five-point Biacore 8K \gls{spr} measurements for a
        subset of antibodies from the affinity benchmark in \cref{fig:benchmark}
        (primary screen by Carterra \gls{htspr}), acquired as described in
        \cref{sec:supp_biacore} and ordered alphabetically by target. Solid
        lines show double-referenced sensorgrams and dark dashed lines show
        global 1:1 kinetic fits, with fitted \kd{} values indicated. Purple
        denotes \gls{vhh}--Fc and red \gls{igg}, with traces fading to grey as
        analyte concentration decreases. Asterisks
        (\(\mathrm{K}_{\mathrm{D}}^*\)) mark oligomeric analytes potentially
        influenced by avidity (\cref{tab:supp_antigens}). For oligomeric
        analytes and curves with slow dissociation over the \SI{180}{\second}
        window or biphasic/bulk-shift deviations from a 1:1 model (notably
        TNF\(\alpha\) \texttt{LL\_bench\_F4}), fitted \kd{} values confirm
        strong binding but represent apparent estimates that can vary with
        surface density and assay format relative to the primary Carterra
    screen.}
    \label{fig:supp_benchmark_spr}
\end{figure}

\subsection{Protein production and construct formats}
\label{sec:supp_protein_production}

\subsubsection{Antibody synthesis and purification for biophysical
binding experiments against a panel of benchmark proteins}
\label{sec:supp_benchmark_production}

Designs were produced by transient expression in CHO cells. DNA sequences
encoding each design were codon-optimized, synthesized, and subcloned into a
mammalian expression vector. Designs against CD16a were made with silencing
LALA mutations in the Fc region, as the target antigen displayed affinity for
Fc. CHO cells were maintained at \SI{37}{\degreeCelsius} and \SI{5}{\percent}
CO\textsubscript{2} on an orbital shaker and were seeded at an appropriate
density one day prior to transfection. On the day of transfection, plasmid DNA
and transfection reagent were combined at an optimized ratio and added to the
cultures. Transient expression in CHO cells was performed according to standard
protocols, including post-transfection feed supplementation. Cell
culture supernatant was harvested via centrifugation. Clarified cell
culture mixtures were loaded onto an affinity capture step, and after washing
and elution the eluted fractions were pooled and buffer-exchanged into the
final formulation buffer. Purified material was analysed by CE-SDS or SDS-PAGE
and by SEC-HPLC to confirm molecular weight and purity, and protein
concentration was determined by absorbance at \SI{280}{\nano\metre}.

\subsubsection{Antibody synthesis and purification for biophysical
specificity experiments}
\label{sec:supp_specificity_production}

Antibody genes were PCR-assembled from synthetic primers, joined into
full-length constructs, and cloned into expression vectors. Clones were
verified by sequencing. Plasmid DNA was prepared, quantified, and re-confirmed
by sequencing prior to transfection. CHO cells were recovered, passaged, and
transfected by electroporation, then cultured and fed for antibody production.
Secreted antibodies were purified by Protein A or Protein G affinity
chromatography, and eluted fractions were dialysed into PBS. Purified
antibodies were assessed for concentration, purity, and endotoxin by CE-SDS
or SDS-PAGE, SEC-HPLC and LAL assays.

\subsubsection{Antibody synthesis and purification for GLP-1R
functional characterization}
\label{sec:supp_membrane_production}

GLP-1R-binding designs were produced as described in
\cref{sec:supp_specificity_production}. Purified proteins were formulated in
PBS, pH 7.2--7.4, normalized to \SI{1}{\milli\gram\per\milli\litre} and
aliquoted for functional characterization.

\subsubsection{Antibody synthesis and purification for functional and
binding characterization of membrane-bound proteins}
\label{sec:supp_kv13_production}

Designs against membrane targets were produced as VHH--Fc and IgG constructs,
as described in \cref{sec:supp_specificity_production}. Purified proteins were
formulated in PBS, pH 7.2--7.4, and assessed by reducing and non-reducing
SDS-PAGE and size-exclusion chromatography. Material was normalized to
\SI{1}{\milli\gram\per\milli\litre} and aliquoted before use. Samples that
developed visible precipitate during preparation were clarified before
aliquoting and subjected to repeat quality-control measurements.

\subsubsection{Protein production and purification for X-ray crystallography}

Human 14-3-3\(\beta\) (residues 1--246) and LL\_struc\_Q7 were expressed in T7
Express cells. Cultures were grown in Terrific Broth, induced with IPTG, and
incubated overnight at \SI{18}{\degreeCelsius}. Cells were harvested and lysed,
and soluble proteins were purified by Ni-NTA affinity chromatography. Affinity
tags were removed using TEV protease, followed by a second Ni-NTA
chromatography step to recover the cleaved proteins. Proteins were further
purified by size-exclusion chromatography and formulated in
\SI{20}{\milli\molar} Tris, \SI{150}{\milli\molar} NaCl, and \SI{5}{\percent}
glycerol, pH 7.5. Expression, purity, and tag removal were assessed by reducing
SDS-PAGE. Purified proteins were concentrated, aliquoted, snap-frozen, and
stored at \SI{-80}{\degreeCelsius}.

\subsubsection{Protein production and purification for cryo-EM}

Antigen proteins were obtained commercially (\cref{tab:supp_antigens}).
Fabs were produced as described in
\cref{sec:supp_specificity_production} and formulated in sodium acetate buffer
containing \SI{0.2}{\molar} L-arginine, pH 5.5. Protein concentrations were
determined by absorbance at \SI{280}{\nano\metre}, and product quality was
assessed by CE-SDS and size-exclusion chromatography. Antigens were
buffer-exchanged before complex assembly.

\subsection{Binding and specificity assays}
\label{sec:supp_binding_assays}

\subsubsection{Five-point binding affinity by \gls{htspr} on Carterra LSA-XT
for biophysical binding experiments against a panel of benchmark proteins}

Affinities were determined by surface plasmon resonance on a Carterra LSA-XT
instrument. Antigen quality was assessed using a commercially obtained known
binding partner, either a known ligand or a biosimilar. Running buffer was
prepared by diluting 10\texttimes{} HBSTE (Carterra, cat. no. 3630) to
1\texttimes{} and degassing by ultrasonication for \SI{10}{\minute}, and all
measurements were performed at \SI{25}{\degreeCelsius} in 1\texttimes{} HBSTE.
Ligands were captured onto a Carterra PAG HC30M sensor chip (cat. no. 4292),
and analyte was diluted in running buffer and injected over the captured
surface as a concentration series. Surfaces were regenerated between cycles
with \SI{10}{\milli\molar} glycine-HCl, pH 2.0. Samples were presented from
clear 96-well U-bottom polystyrene microplates (Greiner, cat. no. 650101). Data
were processed in Carterra Kinetics software, using the reference channel
together with blank running buffer injections in each cycle for double
referencing of the resonance unit traces, and sensorgrams were globally fitted
to a 1:1 binding model to determine \kon{}, \koff{}
and \kd{}.

\subsubsection{Five-point binding affinity by \gls{spr} on Biacore 8K}
\label{sec:supp_biacore}

Antigen quality was assessed using commercially obtained known binding
partners, either a known ligand or a biosimilar. Binding affinities were
measured by surface plasmon resonance (SPR) using a Biacore 8K instrument
(Cytiva) at
\SI{25}{\degreeCelsius} in 1\texttimes{} HBS-EP+ running buffer, pH 7.4.
Antibody designs were captured on a Series S Sensor Chip Protein A (Cytiva)
using a \SI{30}{\second} injection, with loading concentrations adjusted for
each sample. Target antigens were injected over the reference and
antibody-containing flow cells as five-point, twofold serial dilution series,
with concentration ranges selected for each interaction. Association was
monitored for \SI{120}{\second} at a flow rate of
\SI{30}{\micro\litre\per\minute}, followed by dissociation in running buffer
for \SI{180}{\second}, extended to \SI{1200}{\second} for SAE1. The sensor
surface was regenerated using \SI{10}{\milli\molar} glycine-HCl, pH 1.5.
Sensorgrams were double-referenced by subtracting the reference flow-cell
response and blank running-buffer injections. Data were processed using Biacore
8K Evaluation Software version 5.0 to determine association and dissociation
rate constants and equilibrium dissociation constants.

\subsubsection{Five-point binding affinity by \gls{spr} on Carterra LSA-XT for
specificity experiments}

Binding measurements were performed using a Carterra LSA-XT instrument with
PAG HC30M sensor chips in 1\texttimes{} HBS-EP+ running buffer at
\SI{25}{\degreeCelsius}. Antibodies were captured from solutions at
\SI{2}{\micro\gram\per\milli\litre} for \SI{10}{\minute}. Following a
\SI{60}{\second} baseline, target protein was injected as a threefold dilution
series with a maximum concentration of \SI{300}{\nano\molar}. Association and
dissociation were monitored for \SI{300}{\second} and \SI{900}{\second},
respectively. Concentrations were applied in ascending order, with buffer
injections included before the analyte series. Following completion of the
titration, surfaces were regenerated using three \SI{20}{\second} injections of
\SI{10}{\milli\molar} glycine-HCl, pH 2.0. Sensorgrams were analysed using
Carterra Kinetics software and fitted to a 1:1 Langmuir binding model to
estimate association and dissociation rate constants and equilibrium
dissociation constants.

\subsubsection{Carterra binding hit criteria}
Binding hits required a positive binding call and a fitted \kd{} below
\SI{1}{\micro\molar}. Sensorgrams were assessed using a minimum response
threshold of 25 response units for the Carterra LSA and 10 response units for
the LSA-XT, a residual standard deviation below \SI{10}{\percent} of
\rmax{}, and an
observed response of at least \SI{50}{\percent} of \rmax{},
where \rmax{} is the
fitted maximum binding response. Inconclusive measurements were classified
as non-hits.

\subsubsection{Nonspecific binding by PAIA-ovalbumin}
\label{sec:supp_developability}

Nonspecific binding was assessed using the PA-DEV-OVA assay (PAIA Biotech; lot
IA26BA0007) in a 384-well plate containing ovalbumin-coated capture beads.
Samples were diluted 1:30 in double-distilled water to concentrations of
\SIrange{5}{20}{\micro\gram\per\milli\litre}. Each well received
\SI{40}{\micro\litre} of PAIA Mix containing the fluorescent nanobody reagent,
followed by \SI{20}{\micro\litre} of diluted sample. Plates were sealed with
adhesive film and mixed on an orbital shaker at \SI{2200}{\rpm} for
\SI{30}{\minute}, followed by \SI{1500}{\rpm} for \SI{10}{\minute}. Plates were
then centrifuged at 1,500\texttimes{}\(g\) for \SI{1}{\minute}. Fluorescence
was measured using a SpectraMax M5 plate reader (Molecular Devices) in
bottom-read mode with excitation at \SI{640}{\nano\metre} and emission at
\SI{670}{\nano\metre}. Samples were measured in duplicate, and mean
fluorescence signals were reported in arbitrary units. Lenzilumab and denosumab
were included as high nonspecific-binding controls, while bevacizumab and water
served as low-binding and blank controls. Lower fluorescence indicated greater
nonspecific binding to ovalbumin.

For normalization (\cref{fig:bispecific}), lenzilumab served as the
nonspecific-binding control and bevacizumab as the low-binding control.
Normalized PAIA-OVA scores were
calculated as \((F_{\mathrm{bevacizumab}}-\bar F_{\mathrm{sample}})/
(F_{\mathrm{bevacizumab}}-F_{\mathrm{lenzilumab}})\), where
\(\bar F_{\mathrm{sample}}\) is the mean of duplicate fluorescence
measurements. Scores at or below 0.5 indicate low nonspecific binding.

\subsection{Bispecific assembly and simultaneous-binding measurements}
\label{sec:supp_bispecific_assays}

\subsubsection{Production, purification, and assembly}

Bispecific antibodies were produced in three formats: tetravalent
\gls{igg}--\gls{scfv} fusions, knobs-into-holes (KiH) antibodies with CH1/CL
domain swap, and arm-swap bispecific \glspl{igg} (ASBs) assembled by
\gls{fab}-arm exchange~\autocite{labrijn2013efficient}. The panel
comprised 20 \gls{igg}--\gls{scfv}, 16 KiH, and 16 ASB
constructs assembled from independently designed binding domains, together
with parental monoclonal antibodies.

Parental antibodies were prepared as described for monoclonal antibodies in
\cref{sec:supp_specificity_production}. For the reduction step, two parental
antibodies at \SI{1}{\milli\gram\per\milli\litre} were mixed and
2-mercaptoethylamine (2-MEA) was added to a final concentration of
\SIrange{25}{100}{\milli\molar}, optimized for each antibody pair and format.
Mixtures were incubated at \SI{31}{\degreeCelsius} for \SIrange{4}{6}{\hour}
with gentle agitation. Reducing agent was removed by dialysis, and samples
were oxidized overnight at \SI{4}{\degreeCelsius} with gentle agitation.
Sample purity was assessed by SEC-HPLC and SDS-PAGE, and heterodimer pairing
by intact-mass spectrometry. Material with purity below \SI{85}{\percent}
underwent additional polishing.

\subsubsection{Simultaneous binding by sequential biolayer interferometry}

The ability of bispecific antibodies to engage both target antigens was
assessed by sequential \gls{bli} using an Octet RH96 instrument (Sartorius)
and Protein~A biosensors (cat. no. 18-5012). Measurements were performed at
\SI{30}{\degreeCelsius} in PBS containing \SI{0.05}{\percent} Tween-20 with
agitation at \SI{1000}{\rpm}. Following a \SI{60}{\second} baseline,
antibodies were loaded at \SI{5}{\micro\gram\per\milli\litre} for
\SI{150}{\second}, producing loading responses of approximately
\SIrange{1.17}{3.89}{\nano\metre}. Sensors were equilibrated for a further
\SI{60}{\second} before exposure to the first antigen at \SI{1}{\micro\molar}
for \SI{200}{\second}.

An intermediate \SI{30}{\second} step was performed in either running buffer
or a solution containing the first antigen, followed by a \SI{150}{\second}
exposure to the second antigen. Depending on the assay configuration, this
final step contained the second antigen alone at \SI{1}{\micro\molar} or a
mixture of both antigens prepared by combining equal volumes of
\SI{2}{\micro\molar} stocks. Antigen pairs were tested in both binding orders.
Sensors were regenerated using \SI{10}{\milli\molar} glycine-HCl, pH~1.5, for
\SI{30}{\second}. Sequential engagement was assessed from the additional
binding response during exposure to the second antigen.

Of the 52 bispecific constructs
(20 \gls{igg}--\gls{scfv}, 16 KiH, and 16 ASBs), 40 yielded affinity fits to
both intended targets (\cref{fig:bispecific}), whereas 12 bound only one; all
40 dual-target binders underwent sequential-binding and developability
characterization. Constructs were scored as positive in a given antigen order
when the second-step response exceeded \SI{0}{\nano\metre};
sensorgrams for all 40 dual-target binders are shown in
\cref{fig:supp_bsab_sequential}.

\subsection{On-cell binding assay}
\label{sec:supp_cell_binding}

HEK293FT cells (passage \textless{}16) were transiently transfected with pTwist
CMV vectors encoding full-length target proteins using Mirus Bio TransIT-293.
Parallel controls were transfected with vectors encoding off-target proteins.
After \SI{48}{\hour}, cells were detached using TrypLE, assessed for viability,
and resuspended in calcium- and magnesium-free PBS containing \SI{1}{\percent}
FBS. Samples with \textgreater{}\SI{90}{\percent} viability were plated at
40,000 cells per well and incubated with \SI{1}{\micro\gram} of test antibody
(VHH--Fc or IgG) on ice for \SI{1}{\hour}. Controls included untransfected
cells, target-transfected cells stained with an isotype control, and a
commercially obtained target-binding positive control. Cells were washed and
incubated with FITC-conjugated goat anti-human IgG Fc secondary antibody
(Invitrogen, cat. no. A18830; 1:300) on ice for \SI{30}{\minute}. Following
washing, samples were analysed using an Attune NxT flow cytometer. Preliminary
hits were identified relative to the isotype control in a single-replicate,
high-throughput screen and subsequently reassessed as three independently
stained technical replicate wells relative to three control wells
(\cref{fig:supp_ht_binding_specificity,fig:supp_membrane_representative_flow}).

\subsection{Ion channel functional assay}
\label{sec:supp_ion_channel_assay}

Designed proteins were produced as described in \cref{sec:supp_kv13_production}.
Kv1.3 channel inhibition was measured in Kv1.3-expressing HEK293 cells using a
QPatch 48X automated whole-cell patch-clamp system (Sophion) at room
temperature. Cells were washed and resuspended in extracellular solution
containing \SI{140}{\milli\molar} NaCl, \SI{3.5}{\milli\molar} KCl,
\SI{1}{\milli\molar} MgCl\textsubscript{2}, \SI{2}{\milli\molar}
CaCl\textsubscript{2}, \SI{10}{\milli\molar} D-glucose, \SI{10}{\milli\molar}
HEPES and \SI{1.25}{\milli\molar} NaH\textsubscript{2}PO\textsubscript{4},
adjusted to pH 7.4 with NaOH. The intracellular solution contained
\SI{145}{\milli\molar} KF, \SI{2}{\milli\molar} MgCl\textsubscript{2},
\SI{10}{\milli\molar} EGTA and \SI{10}{\milli\molar} HEPES, adjusted to pH 7.2
with KOH. Following establishment of a high-resistance seal and whole-cell
configuration, stable baseline currents were recorded. Cells were held at
\SI{-80}{\milli\volt} for at least \SI{30}{\second} before depolarization to
\SI[retain-explicit-plus]{+40}{\milli\volt} for
\SI{200}{\milli\second} to elicit outward peak
currents; this voltage protocol was repeated every \SI{30}{\second} for at
least 10 cycles. Designed antibodies were prepared in extracellular solution
supplemented with \SI{0.05}{\percent} F68 and applied sequentially, with each
concentration applied twice and a recording period of at least
\SI{8}{\minute}. Currents recorded in extracellular solution containing
\SI{0.05}{\percent} F68 served as the within-cell vehicle control. Data were
acquired using Sophion Analyzer 6.5. For each concentration, analysis used the
final application, averaging the last three data points before the subsequent
application. Percentage inhibition was calculated as
\(100 \times [1 - (\text{peak current following treatment} /
\text{vehicle-control peak current})]\), and results were reported as mean
\(\pm\) standard deviation.
Current traces for \texttt{LL\_mem\_F7}, the most potent Kv1.3
inhibitor in this panel, are shown in \cref{fig:supp_prot223603_traces}.

\subsection{GPCR functional assays}
\label{sec:supp_gpcr_assays}

Designed proteins were produced as described in
\cref{sec:supp_membrane_production,sec:supp_kv13_production}. GPCR functional
activity was measured as a change in intracellular cAMP in CHO-K1 cAMP Hunter
cell lines stably expressing the target GPCR (\cref{tab:supp_gpcr_cells}),
using the HitHunter cAMP enzyme fragment complementation assay (DiscoverX),
with the stimulation format modified as described below. GLP-1R, which couples
to Gs, was assayed in antagonist mode without forskolin. The Gi-coupled
receptors were assayed with forskolin at a final concentration of
\SI{15}{\micro\molar} for CXCR4 and \SI{20}{\micro\molar} for OPRM1 and CCR5.
Ligands and designed proteins were prepared at 3\texttimes{} final
concentration in cAMP assay buffer containing \SI{0.1}{\percent} BSA. Briefly,
cells were seeded at 10,000 per well in white 384-well plates and assayed
\SIrange{18}{20}{\hour} later. Additions were made as \SI{5}{\micro\litre} of
cAMP assay buffer, \SI{5}{\micro\litre} of ligand and \SI{5}{\micro\litre} of
challenge, all at 3\texttimes{}, into a \SI{15}{\micro\litre} stimulation
volume. In agonist mode, which applied to the Gi-coupled receptors only, ligand
was pre-incubated at \SI{37}{\degreeCelsius} for \SI{30}{\minute}, after which
forskolin was added and incubated for a further \SI{30}{\minute}. In antagonist
mode, ligand was pre-incubated at \SI{37}{\degreeCelsius} for
\SI{60}{\minute}, after which the agonist challenge, set at the
\(\mathrm{EC}_{80}\) and containing forskolin for the Gi-coupled receptors, was
added and incubated for a further \SI{30}{\minute}. cAMP was detected by
chemiluminescence using the HitHunter cAMP detection reagents and read
\SI{3}{\hour} after the final addition on a Revvity EnVision Nexus.
Luminescence was normalized to on-plate positive and negative controls to
obtain percentage activation in agonist mode or percentage inhibition in
antagonist mode, and
curves were fitted by four-parameter logistic regression, with
\(\mathrm{EC}_{50}\) and \(\mathrm{IC}_{50}\) reported. Single-dose screens for
\textmu OR agonism and GLP-1R antagonism are shown in
\cref{fig:supp_oprm1_agonist_screen,fig:supp_glp1r_antagonist_screen},
respectively.

\begin{table}[htbp]
    \centering
    \caption{Cell lines used for cAMP functional assays.}
    \label{tab:supp_gpcr_cells}
    \begin{tabular}{lll}
        \toprule
        Name of cell line & Vendor & Cat. no. \\
        \midrule
        cAMP Hunter CHO-K1 GLP1R Gs & Eurofins DiscoverX & 95-0062C2 \\
        cAMP Hunter CHO-K1 CXCR4 Gi & Eurofins DiscoverX & 95-0081C2 \\
        cAMP Hunter CHO-K1 OPRM1 Gi & Eurofins DiscoverX & 95-0107C2 \\
        cAMP Hunter CHO-K1 CCR5 Gi & Eurofins DiscoverX & 95-0068C2 \\
        \bottomrule
    \end{tabular}
\end{table}

\subsection{pMHC binding and T-cell functional assays}
\label{sec:supp_pmhc_assays}
\subsubsection{Constructs and binding measurements}
Designs targeting KRAS G12V peptide VVGAVGVGK presented by \hla{A*11:01}
were formatted as \glspl{TCE}, with two pMHC-binding \glspl{fab} and an anti-CD3
\gls{scfv} fused to each light-chain C-terminus on a human \gls{igg}1
Fc carrying
LALA-PG substitutions (\cref{fig:pmhc}). The corresponding wild-type peptide
was VVGAGGVGK. \Glspl{TCE} were produced by transient expression in CHO cells
and underwent additional size-exclusion chromatography (SEC) polishing if
their purity by SEC was below \SI{95}{\percent}.

In our cell-based display assay (iCAPS), a stable cell line was loaded with
specified concentrations of antibodies, washed and stained with pMHC target
dextramers (Immudex) and anti-human \gls{igg}1 F(ab')\textsubscript{2}
(Jackson ImmunoResearch). Specific binding signal was calculated as the PE
median fluorescence intensity (MFI) minus the matched no-dextramer baseline,
divided by the \gls{igg} MFI.

\subsubsection{Real-time measurement of T-cell-mediated cytotoxicity}
\label{sec:supp_pmhc_impedance}
\Gls{TCE} activity was measured using an xCELLigence RTCA eSight instrument
and E-Plate VIEW 96 microplates (Agilent Technologies, plate cat. no.
300601020). Complete medium consisted of RPMI 1640, ATCC modification
(cat. no. A1049101), supplemented with \SI{10}{\percent} fetal bovine serum,
GlutaMAX (cat. no. 35050061) and antibiotic--antimycotic (cat. no. 15240062),
all from Gibco, Thermo Fisher Scientific. Background impedance was recorded in
\SI{50}{\micro\litre} of complete medium per well. HEK293T cells (ATCC)
engineered in-house to stably express \hla{A*11:01} were seeded at 10,000
cells per well in an additional \SI{50}{\micro\litre} and monitored during
attachment.

Primary human CD8\textsuperscript{+} T cells were enriched from donor
leukopaks (STEMCELL Technologies), cryopreserved and thawed before use. Donor 3
provided effector cells for the comparative killing time courses. Donor 7
provided effector cells for the effector-to-target (E:T) ratio titration,
peptide scan, peptide-matched control comparisons and representative
imaging. Supplier-provided HLA typing
confirmed that donor 7 carried \hla{A*29:01:01} and \hla{A*29:02:01} and
was therefore \hla{A*11:01}-negative.

Adherent presenter cells were incubated with synthetic KRAS peptides.
The indicated \gls{TCE} (LL\_pmhc\_U4 or LL\_pmhc\_E9) was added
next, followed by CD8\textsuperscript{+} T cells.
Peptide remained present during co-culture at a final concentration of
\SI{10}{\micro\molar} unless otherwise indicated. The final volume was
\SI{200}{\micro\litre} per well. E:T ratios were calculated from the number
of CD8\textsuperscript{+} T cells added and the number of presenter cells
originally seeded. The initial selectivity time courses retained the seeding
medium. For the E:T titration and peptide-scan experiments,
\SI{80}{\micro\litre} of seeding medium was removed before peptide loading,
and CHO-expressed recombinant human IL-2 (STEMCELL Technologies, cat. no.
78036.3) was added with the CD8\textsuperscript{+} T cells to a final
concentration of \SI{100}{IU\per\milli\litre}.

CD8\textsuperscript{+} T-cell addition defined time zero. Co-cultures were
monitored for approximately \SI{48}{\hour}, and the comparative
impedance time courses show the first \SI{48}{\hour}. Representative
brightfield and red nuclear-fluorescence images show the same field over time
within each KRAS G12V and wild-type peptide condition. Images labelled 0 and
\SI{48}{\hour} were acquired \SI{20}{\minute} and \SI{47}{\hour}
\SI{18}{\minute} after CD8\textsuperscript{+} T-cell addition, respectively.
The LL\_pmhc\_U4 E:T titration was evaluated at \SI{22}{\hour}. The peptide
scan and LL\_pmhc\_E9 dose-response analysis were evaluated at \SI{36}{\hour}.

Impedance was reported as cell index (CI), a label-free readout of cell
attachment and spreading on the well electrodes. For the primary analyses,
each well's CI was divided by its last valid reading after \gls{TCE} addition
and before CD8\textsuperscript{+} T-cell addition. At each time point,
relative CI reduction (\%) was calculated as
\(100 \times [1 - (\text{normalized CI of the treated well} /
\text{mean normalized CI of matched no-TCE wells})]\).
No-\gls{TCE} controls contained CD8\textsuperscript{+} T cells and were matched
by plate, peptide and E:T ratio. Technical replicates were summarized after
normalization. For the LL\_pmhc\_E9 dose-response analysis, each well's CI at
\SI{36}{\hour} was normalized to its \SI{6}{\hour} post-CD8 reading before
comparison with matched no-\gls{TCE} controls. A three-parameter logistic fit
to the nine dose means (two or three technical wells per dose), with the lower
asymptote fixed at zero, gave an apparent \(\mathrm{EC}_{50}\) of
\SI{183.6}{\pico\molar} (conditional \SI{95}{\percent} profile interval,
\SIrange{68.9}{938.3}{\pico\molar}).

\Cref{fig:supp_pmhc_off_target,fig:supp_pmhc_binding_titration} show the
peptide--HLA specificity measurements and full binding titrations, respectively.
\Cref{fig:supp_pmhc_cd8_activation,fig:supp_pmhc_matched_controls,fig:supp_pmhc_g12v_titration}
show CD8\textsuperscript{+} T-cell activation with LL\_pmhc\_U4,
peptide-matched impedance controls for both engagers and KRAS G12V
peptide-loading titrations, respectively. These figures appear together in
\cref{sec:supp_figures}.

\subsubsection{Flow cytometric measurement of CD8\textsuperscript{+} T-cell
activation in co-culture}
Freshly isolated donor 7 CD8\textsuperscript{+} T cells were co-cultured with
293T-A11 or parental 293T presenters in 96-well plates. Each well contained
300,000 CD8\textsuperscript{+} T cells and 60,000 presenters (5:1
effector-to-target ratio) in \SI{100}{\micro\litre} of ImmunoCult-XF T Cell
Expansion Medium supplemented with \SI{100}{IU\per\milli\litre} recombinant
human IL-2 (STEMCELL Technologies, cat. nos. 10981 and 78036.3, respectively).
The 293T-A11 co-cultures received \SI{1}{\micro\molar} KRAS G12V peptide,
\SI{1}{\micro\molar} wild-type KRAS peptide, or vehicle alone. Parental 293T
co-cultures received vehicle alone. LL\_pmhc\_U4 was then added at
0.01, 0.1, 0.3, 1,
or \SI{10}{\nano\molar}. Peptide remained present throughout the approximately
\SI{20}{\hour} incubation at \SI{37}{\degreeCelsius} and \SI{5}{\percent}
CO\textsubscript{2}.

Cells were harvested, washed in EasySep Buffer (STEMCELL Technologies,
cat. no. 20144), and stained for \SI{20}{\minute} at \SI{4}{\degreeCelsius} in
the dark with anti-CD8--FITC (RPA-T8, cat. no. 301006), anti-CD3--APC (UCHT1,
cat. no. 300439), anti-CD69--PE (FN50, cat. no. 985202) and anti-CD137--BV421
(4B4-1, cat. no. 309820), each at 1:50 (BioLegend). After two washes, cells
were resuspended in \SI{150}{\micro\litre} of EasySep Buffer containing SYTOX
AADvanced Ready Flow reagent (Invitrogen, cat. no. R37173; two
drops per \si{\milli\litre}), incubated for \SI{15}{\minute} at room
temperature in
the dark, and acquired on an Attune NxT flow cytometer.

Flow cytometry data were analysed in FlowJo v10.10.0 (BD). Lymphocytes were
gated by forward and side scatter, followed by singlet, SYTOX-negative and
CD3\textsuperscript{+}CD8\textsuperscript{+} gates. Fluorescence-minus-one
controls were included for CD69 and CD137. Activation was reported as the
percentage of live CD3\textsuperscript{+}CD8\textsuperscript{+} singlets
double-positive for CD69 and CD137, without background subtraction. Each
plotted point represents one co-culture well.

\subsection{Structural characterization}
\label{sec:supp_structures}

\subsubsection{X-ray crystallography}

Purified human 14-3-3\(\beta\) (residues 1--246) was mixed with LL\_struc\_Q7
at a 1:1.2 molar ratio of target to binder and incubated for \SI{16}{\hour} at
\SI{4}{\degreeCelsius} followed by \SI{30}{\minute} at room temperature. The
complex was separated on a HiLoad 16/60 Superdex 75 pg column, and
complex-containing eluate was pooled and concentrated using an Amicon Ultra-4
centrifugal filter unit with a \SI{10}{\kilo\dalton} molecular-weight cut-off.

Purified 14-3-3\(\beta\)--LL\_struc\_Q7 complex was subjected to
crystallization screening. Crystals suitable for diffraction testing grew in
multiple alkaline polyethylene glycol conditions, including JCSG+ Eco condition
D6 (\SI{0.2}{\molar} MgCl\textsubscript{2}, Tris pH 8.5, \SI{20}{\percent} PEG
8000), PACT Premier Eco condition C5 (PCTP buffer pH 8.0, \SI{25}{\percent} PEG
1500), and PACT Premier condition G6 (\SI{0.2}{\molar} sodium formate, BTP pH
7.5, \SI{20}{\percent} PEG 3350).

The 14-3-3\(\beta\)--LL\_struc\_Q7 structure was determined at
\SI{2.8}{\angstrom} resolution by molecular replacement, with the designed
complex guiding VHH placement. Overlapping symmetry-related VHH orientations
were addressed by refinement in \(P1\) with twinning. Models were rebuilt in
Coot~\autocite{emsley2010coot} and refined in REFMAC, using map averaging to
guide corrections. Initial model and symmetry restraints were reduced during
final refinement, and residues unsupported by density were omitted. Data
collection and refinement statistics are provided in
\cref{tab:supp_xray_stats}.

\begin{table}[htbp]
    \centering
    \footnotesize
    \caption{X-ray data collection and refinement statistics for
        14-3-3\(\beta\)--LL\_struc\_Q7. Statistics for the
        highest-resolution shell (\SIrange{2.872}{2.800}{\angstrom}) are shown
        in parentheses. Refinement was performed with REFMAC~5.8.0430. Wilson
        \(B\) was estimated with \texttt{mmtbx.xtriage} (CCTBX 2025.11), and
        geometry and clash statistics were evaluated with CCTBX (Top8000
        reference data and Reduce/Probe). Average \(B\)-factors are unweighted
    means over non-hydrogen atoms.}
    \label{tab:supp_xray_stats}
    \begin{tabular}{@{}>{\raggedright\arraybackslash}p{0.46\textwidth}
        >{\raggedright\arraybackslash}p{0.48\textwidth}@{}}
        \toprule
        & \textbf{14-3-3\(\beta\)--LL\_struc\_Q7} \\
        \midrule
        Wavelength (\si{\angstrom}) & 0.97625 \\
        Resolution range (\si{\angstrom}) & 81.85--2.80 (2.872--2.800) \\
        Space group & \(P1\) \\
        Unit cell & 56.245, 71.780, 86.262~\si{\angstrom}; 106.88,
        90.00, \SI{113.07}{\degree} \\
        Unique reflections & 28,979 (2,165) \\
        Completeness (\si{\percent}) & 99.88 (99.18) \\
        Wilson \(B\)-factor (\si{\square\angstrom}) & 60.20 \\
        \midrule
        Reflections used in refinement & 27,590 (2,070) \\
        Reflections used for \(R_{\mathrm{free}}\) & 1,389 (95) \\
        \(R_{\mathrm{work}}\) & 0.1994 (0.211) \\
        \(R_{\mathrm{free}}\) & 0.2987 (0.343) \\
        Twin law / twin fractions & \(h, -h-k, -l\) / 0.502,
        0.498 \\
        Number of non-hydrogen atoms & 8,139 \\
        \quad macromolecules & 8,126\textsuperscript{a} \\
        \quad ligands & 0\textsuperscript{a} \\
        \quad solvent & 13 \\
        Protein residues & 1,034 (Chains A--D: 918; Chain E: 116) \\
        RMS(bonds) (\si{\angstrom}) & 0.007 \\
        RMS(angles) (\si{\degree}) & 1.583 \\
        Ramachandran favoured (\si{\percent}) & 97.14 \\
        Ramachandran allowed (\si{\percent}) & 2.86 \\
        Ramachandran outliers (\si{\percent}) & 0.00 \\
        Rotamer outliers (\si{\percent}) & 6.84 \\
        Clashscore & 3.69 \\
        Average \(B\)-factor (\si{\square\angstrom}) &
        67.03 \\
        \quad macromolecules & 67.09 (14-3-3\(\beta\): 67.27;
        LL\_struc\_Q7: 65.60) \\
        \quad solvent & 33.41 \\
        \bottomrule
    \end{tabular}

    \vspace{0.4em}
    \begin{minipage}{0.94\textwidth}
        \scriptsize
        \textsuperscript{a}\,Macromolecular atom count includes 12 methionine
        residues modelled as \texttt{MSE} in chains A--D.
    \end{minipage}
\end{table}

\subsubsection{Cryo-EM sample preparation, imaging and structural analysis}

\paragraph{Cryo-EM sample preparation}

TIGIT and SOMA were combined with their respective Fabs and an
anti-\(\kappa\) light-chain nanobody at antigen:Fab:nanobody molar ratios
of 1:1.2:1.5 and 1.0:0.8:1.3, respectively. Mixtures were incubated on ice
for \SI{20}{\minute} and diluted in PBS to
\SI{0.010}{\milli\gram\per\milli\litre}. After dilution, TIGIT samples
were supplemented with amphipol at 0.5\(\times\) critical micelle
concentration (CMC), and SOMA samples with octyl \(\beta\)-D-glucoside
(OG) at 0.02\(\times\) CMC. Samples were imaged without further dilution.

\paragraph{Cryo-EM grid preparation and data acquisition}

Preliminary negative-stain imaging and cryo-EM grid screening on a
\SI{200}{\kilo\volt} Glacios microscope were used to assess sample quality and
select grid conditions for high-resolution data collection. For the final
TIGIT and SOMA datasets, graphene oxide grids with 1/1 and 1.2/1.3 hole
patterns, respectively, were hydrophilized using a PELCO EasiGlow system.
Grids were vitrified using a Vitrobot Mark IV (Thermo Fisher Scientific)
at \SI{4}{\degreeCelsius} and \SI{95}{\percent} relative humidity. Grids were
blotted for \SI{6}{\second} at blot force 0 and wait time \SI{0}{\second},
plunge-frozen in liquid ethane, and stored in liquid nitrogen.

High-resolution datasets were acquired on a Titan Krios transmission electron
microscope operated at \SI{300}{\kilo\volt} and
equipped with a Gatan Quantum 967 LS imaging filter and a Gatan K3 direct
electron detector. Automated acquisition was performed using
Leginon~\autocite{suloway2005leginon} at a nominal magnification of
105,000\(\times\) and a calibrated pixel size of \SI{0.823}{\angstrom}. Data
were acquired with a \SI{1.4}{\second} exposure (35 frames at
\SI{0.04}{\second} intervals) and a total accumulated dose of
\SI{51.06}{\text{e}^{-}\per\square\angstrom} (TIGIT) or
\SI{52.17}{\text{e}^{-}\per\square\angstrom} (SOMA).

A total of 9,636 movies were collected for TIGIT and 9,576 for SOMA,
both over a nominal defocus range of
\SIrange[range-phrase={ to }]{-0.8}{-1.8}{\micro\metre}.

\paragraph{Cryo-EM data processing}

High-resolution datasets were processed in cryoSPARC
v4.7.1~\autocite{punjani2017cryosparc}. Movies were motion-corrected, and
contrast transfer function (CTF) parameters were estimated using CTFFIND4 as
implemented in cryoSPARC~\autocite{rohou2015ctffind4}. Micrographs were
manually curated to retain those with CTF-resolution estimates better than
\SI{5}{\angstrom}. Particles were selected using blob or template picking,
extracted in boxes approximately \SI{238}{\angstrom} wide, and subjected to
three to five rounds of reference-free two-dimensional classification. Classes
containing well-defined particles with discernible secondary-structure features
and different complex orientations were retained for reconstruction.

Selected particles underwent one round of ab initio reconstruction, one round
of heterogeneous refinement with three decoys, and one round of non-uniform
refinement. The highest-resolution map was selected for global CTF refinement,
followed by local resolution refinement and reference-based motion correction.
Final map resolutions were \SI{2.8}{\angstrom} for the TIGIT complex and
\SI{3.3}{\angstrom} for the SOMA complex, using the gold-standard Fourier shell
correlation threshold of 0.143~\autocite{scheres2012overfitting}.

\paragraph{Cryo-EM model building}

The designed TIGIT--Fab complex was used as the starting model for TIGIT.
For SOMA, the antigen structure (\gls{pdb} 1A22) was combined with a generic
Fab model. Starting models were fitted into the cryo-EM maps using UCSF
ChimeraX~\autocite{pettersen2021chimerax}, and Fab variable regions were
adjusted to match the experimental sequences. Manual model building
was performed
in Coot~\autocite{emsley2010coot}, followed by refinement in
PHENIX~\autocite{afonine2018phenix}. Final models were validated against the
half-maps, and stereochemical quality was assessed using
MolProbity~\autocite{williams2018molprobity}. The anti-\(\kappa\) nanobody was
included in both sample preparations but was resolved and modelled only in the
SOMA complex. Data collection, refinement and validation statistics are
provided in \cref{tab:supp_cryoem_stats} and \cref{fig:supp_cryoem_validation}.

\begin{table}[htbp]
    \centering
    \footnotesize
    \caption{Cryo-EM data collection, refinement and validation statistics for
        TIGIT--Fab (LL\_struc\_M4; three-chain model) and
        SOMA--Fab--anti-\(\kappa\) nanobody (LL\_struc\_H9; four-chain
    model).}
    \label{tab:supp_cryoem_stats}
    \begin{tabular}{@{}>{\raggedright\arraybackslash}p{0.42\textwidth}
            >{\raggedright\arraybackslash}p{0.26\textwidth}
        >{\raggedright\arraybackslash}p{0.26\textwidth}@{}}
        \toprule
        & \textbf{TIGIT--Fab} & \textbf{SOMA--Fab--anti-\(\kappa\) Nb} \\
        & (LL\_struc\_M4) & (LL\_struc\_H9) \\
        \midrule
        \multicolumn{3}{@{}l}{\textbf{Data collection and processing}} \\
        Microscope & \multicolumn{2}{l}{Titan Krios (Thermo Fisher
        Scientific)} \\
        Voltage (\si{\kilo\volt}) & 300 & 300 \\
        Detector, mode / energy filter & \multicolumn{2}{l}{Gatan K3,
        counting / Quantum 967 LS (\SI{20}{\electronvolt} slit)} \\
        Automation software & Leginon & Leginon \\
        Nominal magnification & 105,000\(\times\) & 105,000\(\times\) \\
        Pixel size (\si{\angstrom}) & 0.823 & 0.823 \\
        Defocus range (\si{\micro\metre}) & \(-0.8\) to \(-1.8\) &
        \(-0.8\) to \(-1.8\) \\
        Exposure time (\si{\second}) / frames & 1.4 / 35 & 1.4 / 35 \\
        Total dose (\si{\text{e}^{-}\per\square\angstrom}) & 51.06 & 52.17 \\
        Micrographs collected / used (CTF \(< \SI{5}{\angstrom}\)) &
        9,636 / 7,121 & 9,576 / 6,332 \\
        Initial particles (no.) & \(\sim\)4,000,000 & \(\sim\)1,000,000 \\
        Final particles (no.) & 66,826 & 30,975 \\
        Map resolution, GSFSC 0.143 (\si{\angstrom}) & 2.82 (nominal
        2.8) & 3.33 (nominal 3.3) \\
        \midrule
        \multicolumn{3}{@{}l}{\textbf{Refinement}} \\
        Initial model used & Designed TIGIT--Fab & \gls{pdb} 1A22 +
        generic Fab \\
        Model resolution, FSC 0.5 (\si{\angstrom}) & 3.1 & 3.7 \\
        Non-H atoms / protein residues / ligands & 4,018 / 537 / 0 &
        5,284 / 681 / 0 \\
        Protein \(B\) factors, min / max / mean
        (\si{\square\angstrom}) & 5.95 / 116.38 / 52.88 & 14.26 /
        174.93 / 78.72 \\
        R.m.s.d. bonds (\si{\angstrom}) / angles (\si{\degree}) &
        0.002 / 0.585 & 0.004 / 0.737 \\
        \midrule
        \multicolumn{3}{@{}l}{\textbf{Validation}} \\
        MolProbity score & 1.44 & 1.93 \\
        Clashscore & 4.93 & 9.78 \\
        Rotamer outliers (\si{\percent}) & 0.00 & 0.68 \\
        Ramachandran favoured / allowed / outliers (\si{\percent}) & 96.96 /
        3.04 / 0.00 & 93.80 / 5.60 / 0.61 \\
        C\(\beta\) outliers (\si{\percent}) & 0.00 & 0.00 \\
        CaBLAM outliers (\si{\percent}) & 1.55 & 3.74 \\
        Map--model CC (mask / volume) & 0.84 / 0.81 & 0.74 / 0.72 \\
        \bottomrule
    \end{tabular}
\end{table}

\FloatBarrier
\subsection{Commercial antigen reagents}
\label{sec:supp_supporting_data}

\begingroup
\footnotesize
\setlength{\tabcolsep}{3pt}
\renewcommand{\arraystretch}{1.15}
\begin{longtable}{@{}>{\raggedright\arraybackslash}p{0.18\textwidth}
        >{\raggedright\arraybackslash}p{0.09\textwidth}
        >{\raggedright\arraybackslash}p{0.14\textwidth}
        >{\raggedright\arraybackslash}p{0.15\textwidth}
        >{\raggedright\arraybackslash}p{0.18\textwidth}
    >{\raggedright\arraybackslash}p{0.16\textwidth}@{}}
    \caption{Commercial antigen constructs used across binding, functional and
        structural assays. Two TIGIT constructs were used: monomeric
    10917-H08H2 (SPR) and dimeric 10917-H08H3 (cryo-EM).}
    \label{tab:supp_antigens}\\
    \toprule
    Protein name & Species & Vendor & Cat. no. & Tag & Oligomeric state \\
    \midrule
    \endfirsthead
    \toprule
    Protein name & Species & Vendor & Cat. no. & Tag & Oligomeric state \\
    \midrule
    \endhead
    \midrule
    \endfoot
    \bottomrule
    \addlinespace[0.4em]
    \multicolumn{6}{@{}p{\textwidth}@{}}{\footnotesize
        \textsuperscript{a}\,Mouse 14-3-3\(\varepsilon\) is \SI{100}{\percent}
    identical to the human canonical protein sequence.}
    \endlastfoot
    14-3-3\(\beta\) / YWHAB & Human & Sino Biological & 10843-HNCE &
    Untagged; N-terminal GP remnant & Dimer \\
    14-3-3\(\varepsilon\) / YWHAE & Mouse\textsuperscript{a} &
    MedChemExpress & HY-P75549 & N-terminal 6\texttimes{}His & Dimer \\
    4-1BB / CD137 & Human & Sino Biological & 10041-H08H & C-terminal
    His & Monomer \\
    B7-H3 / CD276 & Human & Sino Biological & 11188-H08H & C-terminal
    His & Monomer \\
    CD16a / Fc\(\gamma\)RIIIa, V176 & Human & Sino Biological &
    10389-H08H1 & C-terminal His & Monomer \\
    CD19 & Human & Sino Biological & 11880-H08H & C-terminal His & Monomer \\
    CD20 / MS4A1 & Human & Sino Biological & 11007-H08H-DD &
    C-terminal His & Homodimer / homotetramer \\
    CD27 / TNFRSF7 & Human & Sino Biological & 10039-H08B1 &
    C-terminal His & Dimer \\
    CEACAM5 & Human & ACROBiosystems & CE5-H5226 & C-terminal His & Monomer \\
    CEACAM6 & Human & ACROBiosystems & CE6-H5223 & C-terminal His & Monomer \\
    COL6A3 / endotrophin fragment & Human & Sino Biological &
    16125-HNCH & Untagged & Monomer \\
    CTLA-4 / CD152 & Human & Sino Biological & 11159-H08H &
    C-terminal His & Dimer \\
    DLL3 & Human & Sino Biological & 20010-H08H5 & C-terminal His & Monomer \\
    EGFR / ERBB1 & Human & ACROBiosystems & EGR-H5222 & C-terminal
    His & Monomer \\
    EphA2 & Human & Sino Biological & 13926-H08H & C-terminal His & Monomer \\
    EphA3 & Human & Sino Biological & 11459-H08H & C-terminal His & Monomer \\
    EphA4 & Human & Sino Biological & 11314-H08H & C-terminal His & Monomer \\
    EphA5 & Human & ACROBiosystems & EP5-H52H5 & C-terminal His & Monomer \\
    EphA7 & Human & Sino Biological & 11657-H08H & C-terminal His & Monomer \\
    GLP-1R & Human & Sino Biological & 13944-H49H-B & C-terminal
    His--AVI; biotinylated & Monomer \\
    HER2 / ERBB2 & Human & ACROBiosystems & HE2-H5225 & C-terminal
    His & Monomer \\
    HER3 / ERBB3 & Human & ACROBiosystems & ER3-H5223 & C-terminal
    His & Monomer \\
    IL-17A & Human & ACROBiosystems & ILA-H5243 & N-terminal His & Dimer \\
    IL-17F & Human & GenScript & Z02713-25 & Untagged; additional
    N-terminal Met & Dimer \\
    IL-19 & Human & Sino Biological & 13089-H08H & C-terminal His & Monomer \\
    LAG-3 / CD223 & Human & Sino Biological & 16498-H08H & C-terminal
    His & Monomer / homodimer \\
    Leptin / LEP & Human & Sino Biological & 10221-HNAE & Untagged;
    additional N-terminal Met & Monomer \\
    LOXL2 & Human & ACROBiosystems & LO2-H52H3 & C-terminal His & Monomer \\
    LRRC15 & Human & Sino Biological & 15786-H08H & C-terminal His & Monomer \\
    PD-L1 / CD274 & Human & Sino Biological & 10084-H08H & C-terminal
    His & Monomer \\
    PD-L2 & Human & ACROBiosystems & PD2-H5220 & C-terminal His & Monomer \\
    SAE1 & Human & Sino Biological & 13921-HNCB & N-terminal tag
    cleaved & Monomer \\
    Somatotropin / GH1 (SOMA) & Human & Sino Biological & 16122-H07E
    & N-terminal His & Monomer / minor oligomers \\
    TGF-\(\beta\)1 & Human & ACROBiosystems & TG1-H4212 & Untagged & Dimer \\
    TGF-\(\beta\)2 & Human & ACROBiosystems & TG2-H4215 & Untagged & Dimer \\
    TGF-\(\beta\)3, Latent & Human & ACROBiosystems & TG3-H52H5 &
    N-terminal His & Dimer \\
    TIGIT & Human & Sino Biological & 10917-H08H2 & C-terminal His & Monomer \\
    TIGIT & Human & Sino Biological & 10917-H08H3 & C-terminal His & Dimer \\
    TNF\(\alpha\) & Human & Sino Biological & 10602-H08H & C-terminal
    His & Trimer \\
    Transferrin receptor 1 / TFRC / CD71 & Human & Sino Biological &
    11020-H07H & N-terminal His & Dimer \\
    UBC9 / UBE2I & Human & Sino Biological & 13205-HNCE & Untagged;
    N-terminal GP remnant & Monomer \\
\end{longtable}
\endgroup

\end{document}